# Engineering Ultra-Broadband MXene Metasurface Absorbers for Efficient Solar Thermophotovoltaic Energy Conversion

Rajib Lochan Ghadei, Rishi Maiti*

Department of Physics, Indian Institute of Technology Guwahati, Assam, 781039, India

*Corresponding author’s email: rmaiti@iitg.ac.in

**ABSTRACT**

Efficient solar thermophotovoltaic (STPV) energy conversion requires an optimized absorber–emitter that maximizes solar harvesting while tailoring thermal emission to the photovoltaic (PV) cell's spectral response. Here, we propose an optimized $Ti_3C_2T_x$ MXene-based dual split-ring star metastructure for STPV energy conversion using an InAs PV cell. Moving beyond conventional MXene absorber studies, which primarily focused on absorption or photothermal conversion, this work establishes a complete solar absorption–thermal emission–photovoltaic conversion pathway and quantitatively evaluates its electrical energy-generation capability. The metastructure exploits synergistic gap plasmonic resonance (GPR), localized plasmonic resonance (LPR), and magnetic resonance (MR), while intrinsic material losses promote strong electromagnetic energy dissipation. The optimized design achieves a maximum average absorptivity of 99.86%, a 3720 nm bandwidth above 90% absorptivity, and an AM1.5-weighted total solar absorptance of 99.97%. It also exhibits near-blackbody thermal emission, with total emittance of 99.55–99.86% over 500–1200 K. Integration with an InAs PV cell yields a maximum electrical power density of 0.696 W $cm^{-2}$ and a short-circuit current density of 6.54 A $cm^{-2}$ at 1200 K, corresponding to a TPV efficiency of 11.56%. The integrated STPV system achieves a maximum efficiency of 9.30% at 1200 K under a solar concentration factor of 1000. These results demonstrate the conversion of absorbed solar energy into electrical power through an intermediate thermal-emission process. Furthermore, machine-learning-assisted regression coupled with genetic-algorithm optimization facilitates efficient metastructure design while reducing computational effort. Overall, this work establishes a promising MXene-based platform for medium-temperature solar thermophotovoltaic energy conversion.

***Keywords:*** $Ti_3C_2T_x$ MXene metastructure; Solar Thermophotovoltaics; InAs Photovoltaic Cell; Ultrabroadband Absorption; Thermal Emission; Genetic Algorithm

## 1. Introduction:

The increasing global demand for clean and sustainable energy has stimulated extensive research into efficient technologies for harvesting and converting solar radiation. Although photovoltaic systems directly convert sunlight into electricity, solar thermophotovoltaic (STPV) systems provide an alternative conversion pathway in which incident solar radiation is first absorbed and converted into thermal energy, followed by thermal emission toward a photovoltaic (PV) cell. Such a two-stage conversion process offers additional flexibility in controlling the spectral and thermal characteristics of the radiation incident on the PV cell. In particular, the performance of an STPV system strongly depends on the ability of the absorber–emitter to efficiently capture solar radiation, operate at elevated temperatures, and provide intense thermal emission that can be effectively utilized by the PV cell. Therefore, the development of spectrally broadband and thermally stable absorber–emitters is essential for realizing efficient solar thermophotovoltaic energy conversion [1], [2]. In recent years, metamaterials have emerged as a powerful platform for controlling electromagnetic radiation through carefully engineered subwavelength structures [3], [4], [5]. Metamaterial absorbers have been explored across a wide range of electromagnetic regimes, including microwave [6], [7], terahertz [8], [9], infrared [10], [11], and visible range [12], [13], owing to their ability to tailor light–matter interactions through structural design. For solar-thermal applications, however, the absorber must efficiently interact with radiation spanning the ultraviolet (UV), visible, and near-infrared (NIR) regions, where a major portion (>90%) of the solar energy is concentrated [14], [15]. Achieving such broadband absorption is challenging because a single resonant mode generally provides strong absorption over only a limited spectral range. Therefore, the integration of multiple resonant modes within a carefully designed metamaterial architecture provides an effective strategy for extending the absorption bandwidth and reducing spectral losses. Noble metals such as Au and Ag have been extensively investigated for plasmonic absorbers because of their strong interaction with electromagnetic radiation [16], [17], [18], while refractory metals such as W, Ti, and Cr have received considerable attention for solar-thermal applications owing to their thermal robustness [19], [20], [21]. Nevertheless, the search for alternative materials with strong optical response, tunable electromagnetic properties, and versatile processing characteristics has led to increasing interest in two-dimensional (2D) MXene. Among the MXene family, $Ti_3C_2T_x$ has emerged as a promising material for solar-thermal absorbers owing to its (i) strong electromagnetic response, (ii) broadband optical absorption, (iii) substantial optical losses in solar range (300-2500nm), and (iv) low cost and scalable, which facilitate efficient light confinement and conversion of incident radiation into thermal energy [22], [23]. In addition, its solution-processable nature offers potential advantages for thin-film deposition and integration with patterned optical architectures [24], [25]. These characteristics make $Ti_3C_2T_x$ a promising material platform for designing broadband metamaterial absorbers aimed at efficient solar-energy harvesting and solar-thermal conversion.

The growing interest in MXene for solar-energy harvesting has led to the development of a variety of resonant architectures aimed at extending the absorption bandwidth and improving the stability of optical response. Different MXene-based resonators and multilayer configurations have been investigated to exploit the coupling of multiple electromagnetic modes. For example, Zou et al. reported a hierarchical nanohole-based MXene solar absorber with an average absorptivity of 97.8% and an AM1.5-weighted absorptivity of 98.9%, while maintaining wide-angle and polarization-insensitive absorption. The broadband response was attributed to the coupling of surface plasmon, cavity, and guided-mode resonances [26]. Li et al. reported a truncated-pyramid MXene absorber with more than 99.5% absorption over 0.28–4.34 μm, together with wide-angle and polarization-independent operation [27]. Raj et al. demonstrated a rectangular MXene resonator with an average absorption of 95.67% over multiple broad spectral bands and stable performance up to an incidence angle of 70° [28]. Different MXene resonator geometries have subsequently been explored to broaden the bandwidth of absorption response. Li et al. introduced a circular-rod-cavity MXene absorber that achieved 97.3% average absorption over 280–3162 nm [29]. Ali et al. employed $Ti_3C_2T_x$ with tungsten resonators to obtain an average absorptivity above 95% over 300–2500 nm, with stable absorption up to 60° incidence [30]. Agravat et al. further demonstrated a goblet-ring-shaped MXene/TiN resonator with above 95% absorption over 200–3500 nm and employed neural-network regression to predict its optical response [31]. Similarly, Xing et al. developed an MXene–dielectric–MXene configuration incorporating Si, achieving 94.9% average absorption over 300–3300 nm with robust performance under oblique incidence [32]. A multi-sized metal-resonator architecture integrated with MXene was also reported by Ngobeh et al., achieving approximately 80% average absorption over a broad spectral range and stable operation up to 60° incidence [33]. Beyond conventional geometry-based optimization, machine-learning approaches have increasingly been employed to accelerate the design of nanophotonic and metamaterial absorbers. Convolutional neural networks (CNNs) [34], [35], extra regression tree (ERT) [36], [37], and k-nearest-neighbor (KNN) regression models [38], [39], [40] have been used to learn the relationship between structural parameters and optical absorption, enabling rapid prediction of absorber performance without repeatedly performing full-wave simulations. In parallel, optimization techniques such as genetic algorithms (GA) [41], [42], [43],[44] particle swarm optimization (PSO) [45], [46], [47] and inverse-design strategies [48], [49], [50] have been coupled with data-driven models to identify high-performance structural configurations within large parameter spaces. These approaches substantially reduce the computational burden associated with exhaustive parameter sweeps and provide an efficient route toward performance-oriented metastructure design. Nevertheless, the combined use of ML-assisted regression and evolutionary optimization for metastructures that simultaneously target ultrabroadband solar absorption, wide-angle and polarization-stable operation, robust tolerance to structural variations, efficient thermal emission, and subsequent photovoltaic energy conversion remains relatively unexplored.

Motivated by these challenges, in this work we develop an optimized $Ti_3C_2T_x$ MXene-based dual split-ring star metastructure and extend its investigation beyond conventional absorber performance toward complete solar thermophotovoltaic energy conversion using an InAs PV cell. Unlike conventional MXene absorber studies that primarily terminate at absorption or photothermal conversion, the present work establishes a complete solar absorption–thermal emission–photovoltaic conversion pathway and quantitatively demonstrates its electrical energy-conversion capability. The physical origin of the absorption is systematically investigated through electric- and magnetic-field distributions, impedance matching, Poynting-vector evolution, and power-absorption analysis. The optimized metastructure achieves a maximum average absorptivity of 99.86% with a 3720 nm bandwidth above 90% absorptivity and an AM1.5-weighted solar absorptance of 99.97%. In addition, the structure maintains stable absorption for both TE and TM polarizations up to 60° incidence, exhibits negligible sensitivity to polarization rotation, and shows a maximum average absorptivity variation of only 1.39% under independent ±20% variations in structural parameters, demonstrating strong dimensional tolerance.

Importantly, the metastructure integrates broadband solar absorption and temperature-dependent thermal emission within a unified architecture, thereby linking solar energy harvesting with thermal radiation. The total thermal emittance remains in the range of 99.55–99.86% over 500–1200 K, providing a highly emissive thermal source for photovoltaic conversion. The resulting thermal radiation is subsequently coupled to an InAs PV cell, and the complete thermal-to-electric conversion characteristics are evaluated through the short-circuit current density, open-circuit voltage, electrical power density, fill factor, and TPV efficiency. The proposed system achieves a maximum electrical power density of 0.696 W $cm^{-2}$ and a short-circuit current density of 6.54 A $cm^{-2}$ at 1200 K, with a maximum TPV efficiency of 11.56%. Furthermore, by incorporating concentrated solar input, the integrated system achieves a maximum STPV efficiency of 9.30% at 1200 K and a solar concentration factor of 1000. Beyond its optical and energy-conversion performance, the proposed metastructure is further optimized through a machine-learning-assisted design framework to improve structural performance while reducing computational costs. Eight structural parameters are optimized using FDTD-generated datasets and five regression models, namely XGBoost, K-nearest neighbors (KNN), Random Forest, Extra Trees, and Gradient Boosting, achieving coefficients of determination ($R^2$) ranging from 0.941 to 0.960. The optimized configurations identified through genetic algorithm-assisted optimization are subsequently verified using FDTD simulations. By combining near-unity solar absorption, near-blackbody thermal emission, structural tolerance, and quantitatively demonstrated InAs-based TPV and STPV conversion, this study establishes the potential of the proposed MXene metastructure as an efficient platform for medium-temperature solar thermophotovoltaic energy conversion.

## 2. Design, Simulation, and Solar Absorption Performance of the Dual Split-Ring Star Metastructure:

### 2.1 Design and Numerical Simulation of the Dual Split-Ring Star Metastructure

Figure 1(a) illustrates the three-dimensional (3D) view of the proposed dual split-ring star metastructure absorber with an overall area of $15 \times 15$ $\mu m^2$. The absorber consists of a top MXene ($Ti_3C_2T_x$) metasurface layer, followed by $Al_2O_3$, MXene, tungsten (W), and a silicon substrate. The corresponding unit cell, having a periodicity of $5 \times 5$ $\mu m^2$, is shown in Fig. 1(b). The geometrical parameters include the thicknesses of the $Al_2O_3$ spacer layer ($h_1$), middle MXene layer ($h_2$), and tungsten layer ($h_3$), as well as the heights of the outer split ring ($h_4$), inner split ring ($h_5$), and star resonator ($h_6$). The opening angles of the inner and outer split rings are denoted by $\alpha_1$ and $\alpha_2$, respectively. The optimized geometrical parameters of the proposed metastructure are listed in Table 1.

**Table 1.** Final Optimized design parameters of the proposed metastructure absorber

| $h_1$ | $h_2$ | $h_3$ | $h_4$ | $h_5$ | $h_6$ | $\alpha_1$ | $\alpha_2$ |
| --- | --- | --- | --- | --- | --- | --- | --- |
| 110 nm | 480 nm | 195 nm | 808 nm | 705 nm | 550 nm | 20° | 20° |

MXene has emerged as a highly promising material for solar-thermal energy harvesting owing to its excellent broadband absorption characteristics, high thermal stability, environmental compatibility, and tunable optical properties [51], [52].The top MXene metasurface enhances light trapping through strong electromagnetic resonances, while the intermediate MXene layer further absorbs the remaining optical energy not captured by the upper metasurface. The $Al_2O_3$ layer is sandwiched between the top metasurface and the middle MXene layer, acting as a dielectric spacer and anti-reflection layer. It promotes multiple reflections and enhanced light confinement within the absorber, thereby increasing the overall absorption efficiency. The thickness of the middle MXene layer ($h_2$) was chosen to be sufficiently large to absorb most of the incident electromagnetic energy. To completely suppress optical transmission, a tungsten ground layer was incorporated beneath the MXene layer. Due to its high extinction coefficient and metallic nature, tungsten effectively blocks transmitted radiation, resulting in nearly zero transmission across the operating wavelength range.

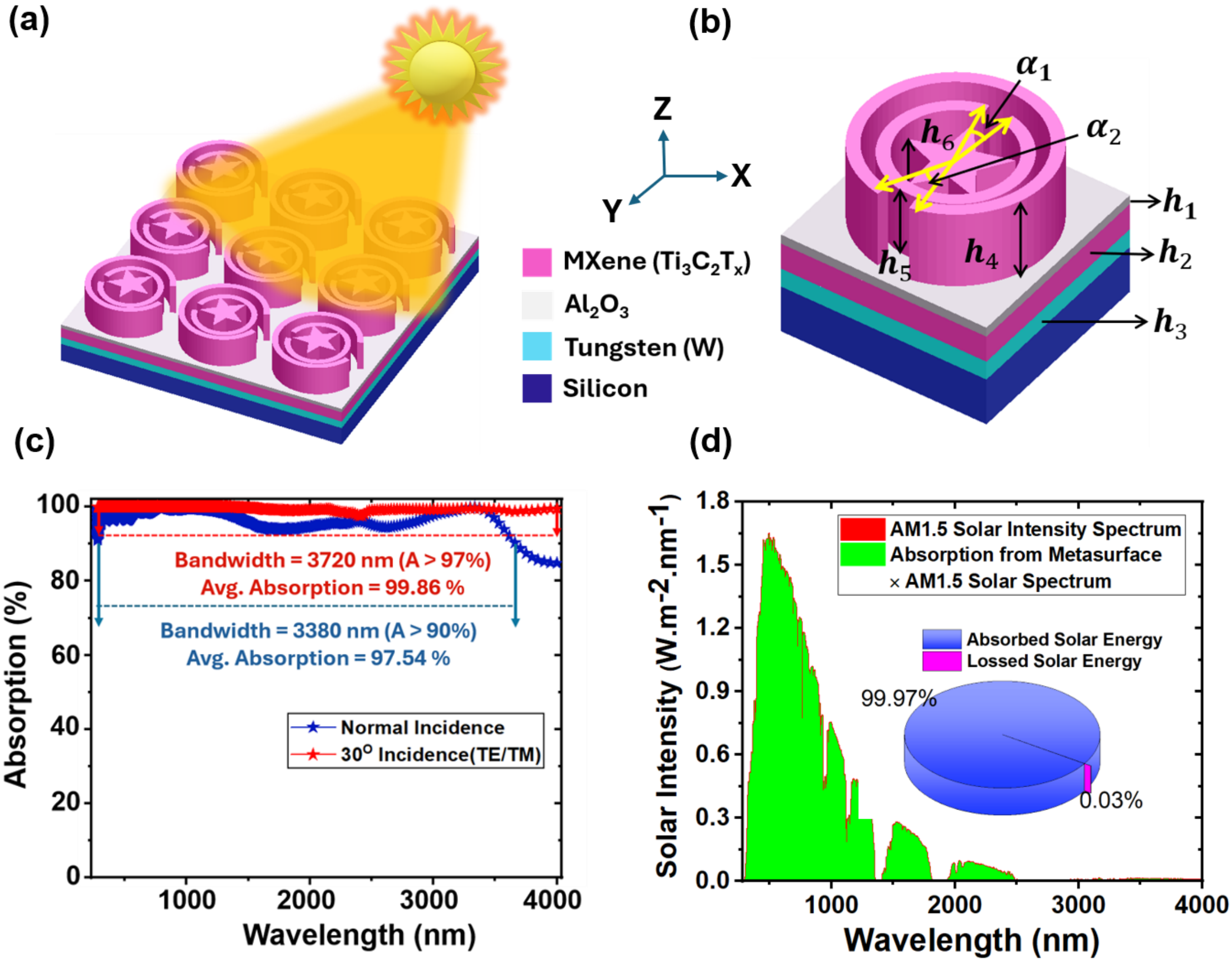

Fig. 1. (a) Three-dimensional schematic of the proposed MXene-based dual split-ring star metastructure absorber. (b) Unit-cell geometry and optimized design parameters. (c) Ultra-broadband absorption spectrum exhibiting an average absorption of 99.86% over 280–4000 nm. (d) Comparison of the absorber response with the AM1.5 solar spectrum, yielding a solar absorption absorptance of 99.97%; inset shows the absorbed and lost solar energy fractions.

The optical performance of the proposed metastructure was numerically investigated using the finite-difference time-domain (FDTD) method. A plane-wave source was employed to illuminate the structure under different polarization states, including unpolarized, transverse electric (TE), and transverse magnetic (TM) polarizations, as well as different angles of incidence. The simulation wavelength range was chosen from 280 nm to 4 μm, covering the ultraviolet, visible, near-infrared, and short-wave infrared regions of the solar spectrum. The wavelength-dependent complex refractive indices of MXene, $Al_2O_3$, and tungsten were obtained from the experimental data reported by Panova *et al.*, Franta *et al.*, and Weaver *et al.*, respectively [53], [54], [55]. Air was considered as the surrounding medium with a refractive index of 1. After defining the material properties and geometrical structure, a three-dimensional FDTD simulation region was established with an appropriate mesh surrounding the metastructure. Two ports were placed above and below the structure. The upper port acted as the excitation source port, while both ports were used to calculate the scattering parameters. The simulation time was set to 1000 fs, and the operating temperature was maintained at 300 K. An automatic non-uniform mesh with a mesh accuracy of 3 and a stability factor of 0.99 was employed to ensure computational efficiency and numerical stability [56]. Periodic boundary conditions were applied along the x- and y-directions to represent the infinite periodic metasurface array, whereas perfectly matched layer (PML) boundary conditions were applied along the z-direction to eliminate artificial reflections from the simulation boundaries [57]. The electromagnetic field distributions were obtained using frequency-domain field and power monitors positioned along both the XY and YZ planes.

The reflection and transmission coefficients of the metastructure were calculated from the scattering parameters $S_{11}$ and $S_{21}$, respectively. $S_{11}$ is obtained from the upper source port, and $S_{21}$ from the lower port. The absorption percentage of the proposed metastructure is then calculated using [58]:

$$A(\lambda) = (100 - R(\lambda) - T(\lambda))\,\% \tag{1}$$

where $R(\lambda) = 100 \times |S_{11}|^2$ and $T(\lambda) = 100 \times |S_{21}|^2$. Substituting these values in equation (1), the absorption can be expressed as:

$$A(\lambda) = 100 \times (1 - |S_{11}|^2 - |S_{21}|^2)\,\% \tag{2}$$

Since the tungsten ground layer effectively suppresses transmission ($T \approx 0$), Eq. (2) can be approximated as:

$$A(\lambda) = 100 \times (1 - |S_{11}|^2 - |S_{21}|^2)\,\% \tag{3}$$

which indicates that near-unity absorption can be achieved by minimizing the reflection from the metastructure.

### 2.2 Absorption and Solar Performance of the Dual Split-Ring Star Metastructure

The ultra-broadband near-unity absorption performance of the proposed metastructure is presented in Fig. 1(c). Due to the unique dual split-ring star geometry and optimized multilayer configuration, the absorber achieves an exceptional average absorption of 99.86% over the wavelength range of 280–4000 nm, at 30 degrees incident angles under both TE and TM polarizations. The structure exhibits an ultra-broad absorption bandwidth of approximately 3720 nm, maintaining an average absorption greater than 97% throughout the entire spectral range. For normally incident unpolarized light, the metastructure achieves an average absorption of 97.54% with an absorption bandwidth of approximately 3380 nm, where the absorption remains above 90%. These results demonstrate the excellent broadband absorption capability of the proposed design across the ultraviolet, visible, and near-infrared regions.

Figure 1(d) compares the absorption spectrum of the metastructure with the standard Air Mass 1.5 (AM1.5) solar irradiance spectrum. The red-shaded region represents the incident solar irradiance, while the green-shaded region corresponds to the absorbed solar energy. The substantial overlap between these two regions indicates that the proposed metastructure can effectively harvest nearly all incident solar radiation with negligible optical losses. To quantitatively evaluate the solar energy absorption capability, the total solar absorptance under AM1.5 global illumination conditions is calculated as [57]:

$$\alpha_{\text{total}} = \frac{\int_{\lambda_{\min}}^{\lambda_{\max}} A(\lambda)\, I_{\text{AM1.5}}(\lambda)\, d\lambda}{\int_{\lambda_{\min}}^{\lambda_{\max}} I_{\text{AM1.5}}(\lambda)\, d\lambda} \tag{4}$$

where $\alpha_{\text{total}}$ denotes the total solar absorptance, $A(\lambda)$ represents the wavelength-dependent absorption of the metastructure, and $I_{\text{AM1.5}}(\lambda)$ is the spectral solar irradiance under AM1.5 global conditions. The inset pie chart in Fig. 1(d) reveals an outstanding solar absorption of 99.97%, corresponding to a loss of only 0.03%. Such an exceptionally high solar absorption highlights the strong potential of the proposed MXene-based metastructure for solar-thermal energy harvesting, photothermal conversion, and other renewable energy applications.

## 3. Optimization of the Dual Split-Ring Star Metastructure

## 3.1 Design Evolution and Comparative Analysis of the Proposed Metastructure

The final dual split-ring star metastructure shown in Fig. 2(d) was obtained after several design iterations. The evolution of the design was guided by the absorption performance of each intermediate metastructure over the entire wavelength range of 280–4000 nm. The design process begins with a star-shaped MXene metasurface, as illustrated in Fig. 2(a). Under normal incidence, this configuration achieves an average absorption of 85.34% over the wavelength range of 280–4000 nm. Although near-unity absorption is observed within the wavelength range of 900–1350 nm, the absorption bandwidth is relatively narrow, making the design unsuitable for efficient ultra-broadband solar absorption. To improve the absorption performance, the star metasurface is replaced with a split-ring MXene metasurface, as shown in Fig. 2(b). This modification significantly enhances the absorption over a broader wavelength range of 280–3300 nm, resulting in an average absorption exceeding 91%.

Subsequently, a dual split-ring metasurface with two oppositely oriented split-ring openings is introduced, as depicted in Fig. 2(c). This configuration further enhances the absorption performance, exhibiting strong absorption over the wavelength ranges of 280–1400 nm and 2500–3200 nm. However, a noticeable reduction in absorption remains within the intermediate wavelength region, limiting the ultra-broadband performance. Consequently, the average absorption increases to 95.41%, but the absorber still does not exhibit the desired near-unity response across the entire spectral range.

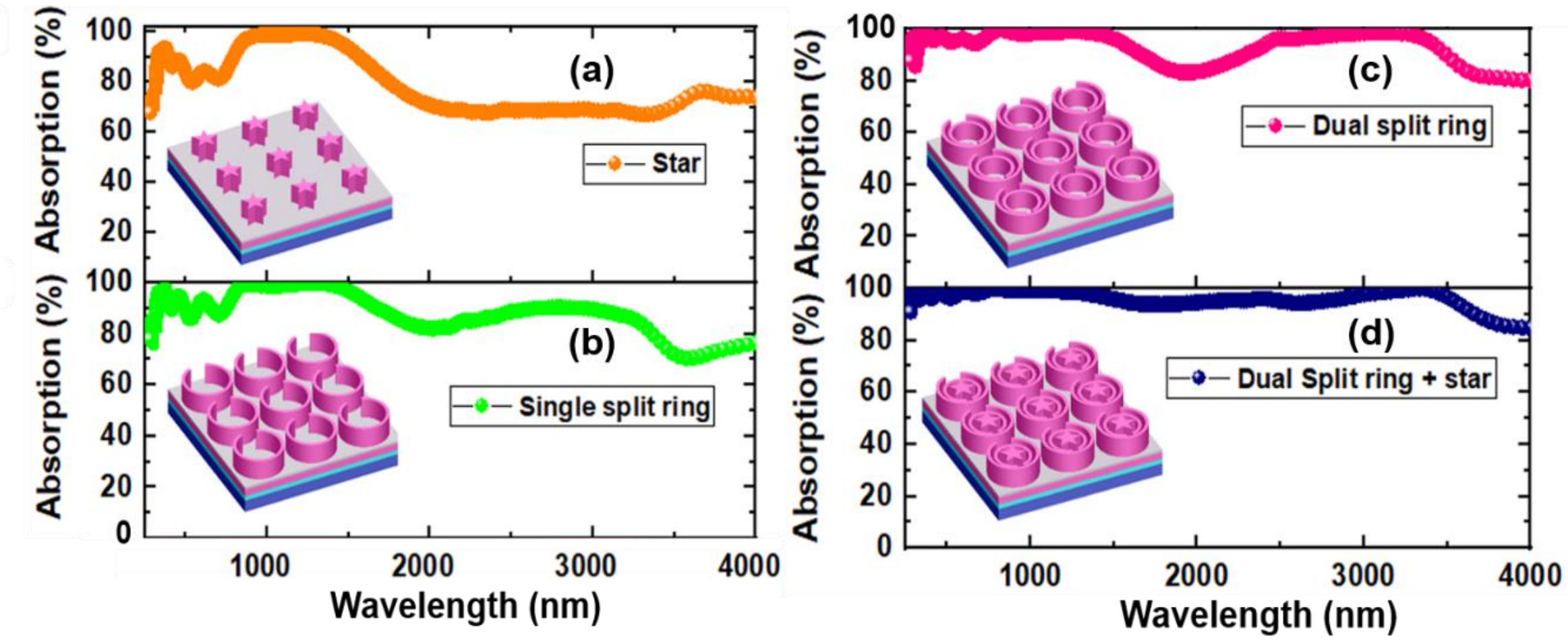

Fig. 2. Evolution of the proposed MXene-based metastructure design. (a) Star-shaped metastructure. (b) Split-ring metastructure. (c) Dual split-ring metastructure. (d) Optimized dual split-ring star metastructure. Corresponding absorption spectra of each design are shown, demonstrating the progressive enhancement in ultra-broadband absorption performance from 280–4000 nm.

Finally, a star-shaped resonator is incorporated at the center of the dual split-ring metasurface, leading to the optimized design shown in Fig. 2(d). The combined resonant effects of the star and dual split-ring structures substantially enhance the light absorption over the entire spectral range, yielding an average absorption of 97.54% under normal incidence across 280–4000 nm. This configuration is therefore selected as the baseline metastructure for further optimization. The geometrical parameters of the finalized design are subsequently optimized using the machine learning-assisted genetic algorithm, as discussed in the following sections.

## 3.2 Geometrical Parameter Variation and Design Optimization

In this section, the optimized ranges of the eight geometrical parameters are determined by systematically investigating their influence on the absorption performance over the wavelength range of 280–4000 nm. Before performing the final optimization using the machine learning-assisted genetic algorithm, a sufficiently large dataset covering a wide range of structural variations is required. Therefore, each design parameter is varied within a suitable range around its expected optimum value to generate a dataset comprising 500 different metastructure configurations. Each configuration consists of a unique combination of the eight structural parameters ($h_1$–$h_6$, $\alpha_1$, and $\alpha_2$) along with its corresponding average absorption. Although all 500 simulated structures are used for training the machine learning models, only five representative absorption spectra for each design parameter are presented in Fig. 3(a)–(h) to illustrate the effect of individual parameter variations. During this investigation, only one parameter is varied at a time while the remaining parameters are maintained at their approximately optimized values.

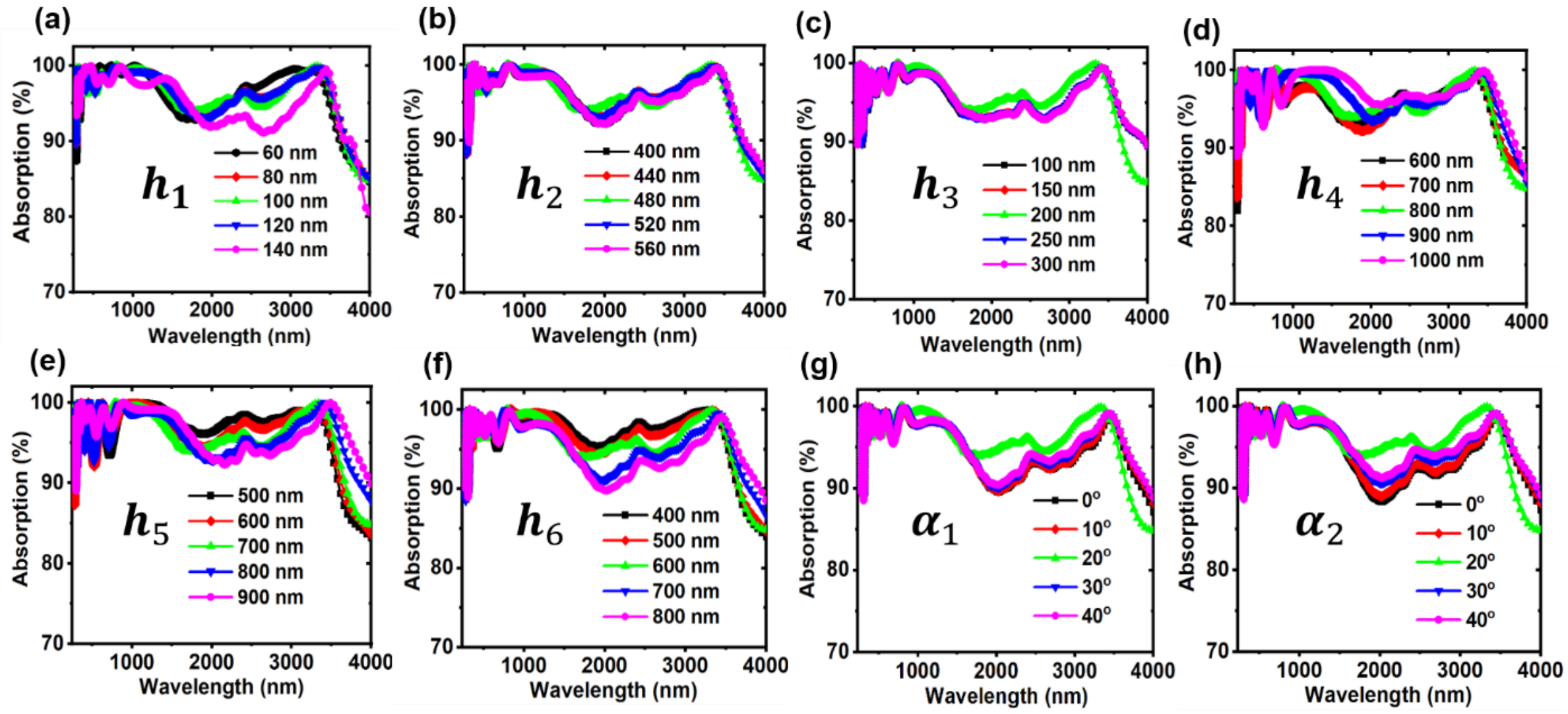

**Fig. 3.** Effect of individual geometrical parameters on the absorption spectrum of the proposed metastructure over the wavelength range of 280–4000 nm. (a) $Al_2O_3$ spacer thickness ($h_1$). (b) Middle MXene layer thickness ($h_2$). (c) Tungsten back-reflector thickness ($h_3$). (d) Outer split-ring height ($h_4$). (e) Inner split-ring height ($h_5$). (f) Star height ($h_6$). (g) Inner split-ring opening angle ($\alpha_1$). (h) Outer split-ring opening angle ($\alpha_2$). The results identify the optimum parameter ranges used for generating the machine learning dataset prior to genetic algorithm optimization.

Figure 3(a) shows the effect of varying the $Al_2O_3$ spacer thickness ($h_1$) from 60 to 140 nm with an interval of 20 nm. The absorber exhibits comparatively lower absorption over the wavelength range of approximately 200–3400 nm when $h_1$ is increased to 140 nm. As the thickness decreases to 120, 100, and 80 nm, the absorption spectra almost overlap, yielding an average absorption close to 97.54% in all three cases. However, when $h_1$ is further reduced to 60 nm, the average absorption decreases to 97.22%. Therefore, the optimum range of $h_1$ is selected between 80 and 120 nm, within which additional data samples are generated for machine learning. The influence of the middle MXene layer thickness ($h_2$) is presented in Fig. 3(b), where $h_2$ is varied from 400 to 560 nm with a step size of 40 nm. The average absorption decreases to 97.18% for both 400 and 560 nm. In contrast, the structures with $h_2$ ranging from 440 to 520 nm maintain an average absorption close to 97.54%. Consequently, this range is selected for generating additional training data. Figure 3(c) illustrates the effect of the tungsten back-reflector thickness ($h_3$). The maximum average absorption of 97.54% is achieved at $h_3 = 200$ nm, whereas the average absorption remains approximately 96.65% for the remaining thicknesses between 100 and 300 nm. This indicates that a tungsten thickness close to 200 nm provides the most effective suppression of transmission while maximizing optical absorption.

The variation of the outer split-ring height ($h_4$) is shown in Fig. 3(d), where $h_4$ is varied from 600 to 1000 nm with an interval of 100 nm. The average absorption reaches 97.11% and 97.23% for $h_4$ values of 1000 and 900 nm, respectively. Similarly, the structures with $h_4$ values of 600 and 700 nm exhibit average absorptions close to 96%. The highest average absorption of 97.54% is obtained at $h_4 = 800$ nm, indicating this value to be close to the optimum design. The effects of the inner split-ring height ($h_5$) and star height ($h_6$) are presented in Fig. 3(e) and Fig. 3(f), respectively. The parameter $h_5$ is varied from 500 to 900 nm, whereas $h_6$ is varied from 400 to 800 nm. In both cases, a noticeable enhancement in absorption is observed within the wavelength range of approximately 1900–3100 nm as the corresponding height decreases. The maximum average absorption of 97.54% is achieved at $h_5 = 700$ nm and $h_6 = 600$ nm, respectively, suggesting these values as the near-optimum geometrical dimensions. Finally, the influence of the inner and outer split-ring opening angles, denoted by $\alpha_1$ and $\alpha_2$, is investigated in Fig. 3(g) and Fig. 3(h), respectively. Both opening angles are varied from 0° to 40°. Among all the investigated cases, an opening angle of 20° produces the highest average absorption of 97.54%. Therefore, additional data samples are generated around this region to enable the machine learning-assisted genetic algorithm to accurately determine the optimized design parameters.

## 3.3 Machine Learning-Assisted Genetic Algorithm Optimization

### 3.3.1 Optimization Framework

In the previous section, the approximate optimum ranges of the structural parameters were identified using FDTD simulations. As illustrated in Fig. 4, the complete workflow of the proposed machine learning-assisted genetic algorithm optimization begins with the generation of an initial FDTD dataset. A total of 500 different metastructure combinations were simulated to obtain their corresponding average absorption values. Since each FDTD simulation requires approximately 7–10 minutes, generating a large number of absorption spectra through direct simulation is computationally expensive and time-consuming. Moreover, although the initial dataset is sufficient for training machine learning models, it is not adequate for efficient genetic algorithm optimization.

To overcome this limitation, several machine learning surrogate models, including XGBoost (XGB), K-Nearest Neighbors (KNN), Random Forest (RF), Extra Trees (ET), and Gradient Boosting (GB), were employed to predict the average absorption of new structural combinations. The initial dataset was divided into 90% training data and 10% testing data using a fixed random seed of 42 to ensure reproducibility. The detailed machine learning architecture, hyperparameters, and training procedure are provided in Sections S1–S3 of the Supporting Information. The performance of each surrogate model was evaluated using the coefficient of determination ($R^2$). Models achieving $R^2 > 0.9$ were considered sufficiently accurate for predicting the absorption of unseen structures. If the prediction accuracy did not satisfy this criterion, additional FDTD simulations were incorporated into the dataset, and the model was retrained until the desired accuracy was achieved. After obtaining a reliable surrogate model, it was used as the fitness evaluator in the genetic algorithm, eliminating the need for computationally expensive FDTD simulations during the optimization process.

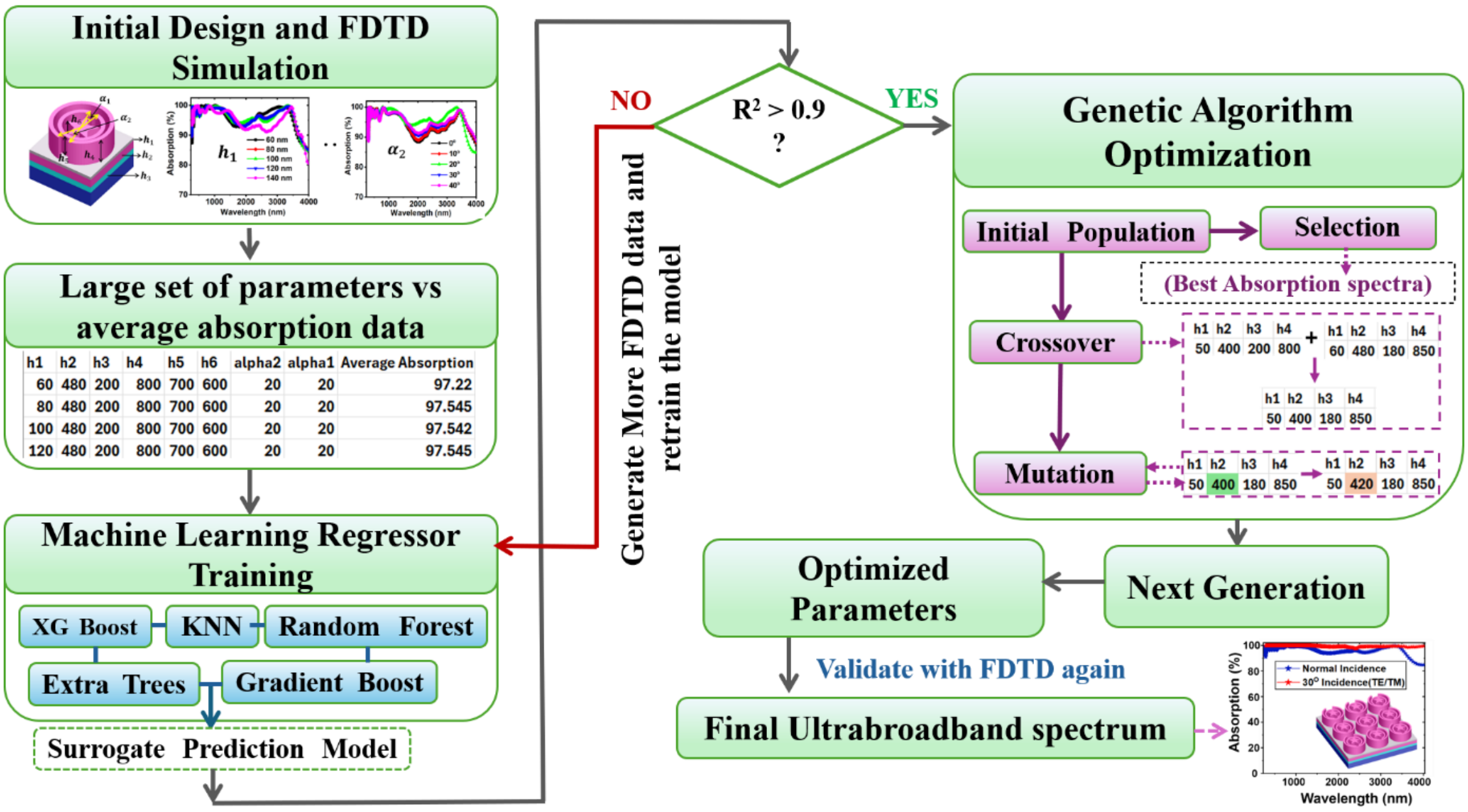

**Fig. 4.** Workflow of the proposed machine learning-assisted genetic algorithm optimization, including FDTD dataset generation, surrogate model training, genetic algorithm optimization, and FDTD validation of the optimized metastructure.

The genetic algorithm first generates an initial population of candidate structures within the predefined parameter ranges. Their average absorption values are rapidly predicted using the trained surrogate model. Through successive selection, crossover, and mutation operations, new generations of structures are created, gradually improving the predicted average absorption until convergence is achieved. The genetic algorithm parameters used in this study are summarized in Section S4 of the Supporting Information. Finally, the optimized structural parameters obtained from the surrogate-assisted genetic algorithm were validated using full-wave FDTD simulations to confirm the accuracy and reliability of the optimization framework.

### 3.3.2 Comparative Performance of ML-GA Optimization

In Fig. 5(a), the prediction accuracy of different ML surrogate models is compared using the coefficient of determination ($R^2$). It can be observed that all five models achieve excellent prediction performance with $R^2$ values greater than 0.94, indicating a strong agreement between the predicted and FDTD-simulated average absorption values. Among all the models, the XGB regressor exhibits the highest prediction accuracy with an $R^2$ score of 0.96, whereas the GB model shows the lowest $R^2$ score of 0.941. The RF, KNN, and ET models achieve $R^2$ scores of 0.946, 0.950, and 0.950, respectively. These high $R^2$ values demonstrate that the initial FDTD dataset generated by varying the eight structural parameters is sufficiently representative for training reliable surrogate models capable of accurately predicting the average absorption of unseen metastructure designs.

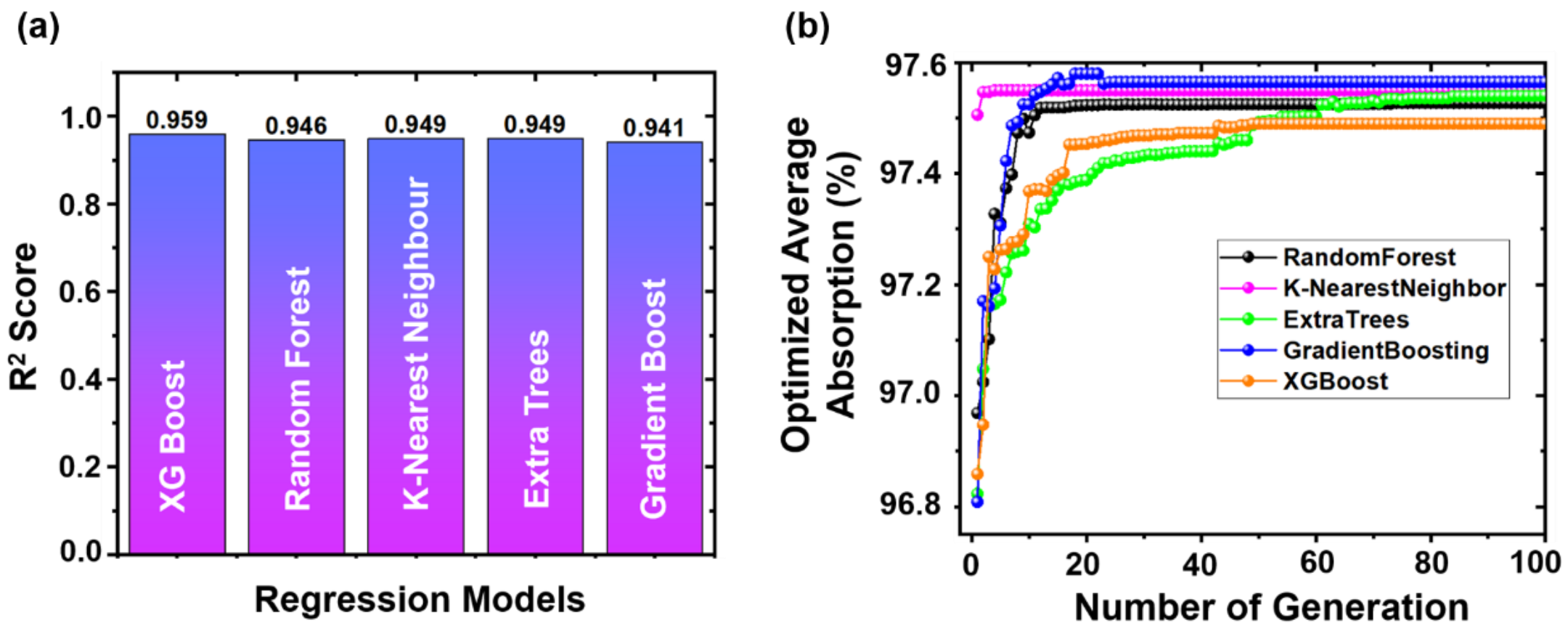

**Fig. 5.** (a) Comparison of the prediction accuracy ($R^2$ score) of different machine learning surrogate models. (b) Convergence curves of the genetic algorithm showing the optimized average absorption as a function of generation for different surrogate models.

The optimization performance of the GA using the trained surrogate models is presented in Fig. 5(b). During the initial generations, the predicted average absorption gradually improves as the algorithm explores the design space through selection, crossover, and mutation operations. After approximately 80 generations, all five surrogate models converge to stable solutions with optimized average absorption values ranging from 97.45% to 97.58%. Beyond this point, only negligible improvements are observed, indicating that the GA has reached convergence. Therefore, a total of 100 generations were considered sufficient to ensure stable optimization without unnecessary computational cost. The optimized structural parameters and their corresponding absorption performance obtained from each surrogate model are presented and discussed in the following section.

### 3.3.3 Optimization Results and FDTD Validation

The optimized structural parameters predicted by the machine learning-assisted genetic algorithm (ML-GA) using different surrogate models are summarized in Table 2. The optimized average absorption under normal incidence remained above 97.5% for all models. Although slight variations are observed among the optimized values obtained from different models, all of them predict nearly identical average absorption values, demonstrating the robustness and consistency of the optimization framework. Based on the collective optimization results and subsequent FDTD validation, the final structural parameters listed in Table 1 were selected for the design and analysis of the proposed metastructure.

**Table 2**. Optimized structural parameters and corresponding predicted average absorption obtained using different machine learning surrogate models coupled with the genetic algorithm.

| ML Models | Optimized Absorption (%) | $h_1$ (nm) | $h_2$ (nm) | $h_3$ (nm) | $h_4$ (nm) | $h_5$ (nm) | $h_6$ (nm) | $\alpha_1$ (°) | $\alpha_2$ (°) |
|---|---|---|---|---|---|---|---|---|---|
| XGBoost | 97.545 | 122.3 | 478.0 | 199.6 | 807.6 | 703.9 | 506.8 | 21.22 | 20.85 |
| Random Forest | 97.526 | 124.2 | 477.6 | 194.1 | 808.6 | 712.0 | 600.3 | 20.58 | 19.41 |
| KNN | 97.550 | 133.5 | 484.9 | 190.6 | 848.9 | 703.5 | 419.6 | 18.99 | 18.90 |
| Extra Trees | 97.541 | 102.2 | 437.4 | 196.7 | 808.5 | 692.7 | 546.3 | 20.00 | 19.82 |
| Gradient Boosting | 97.565 | 111.4 | 485.2 | 196.5 | 803.4 | 705.2 | 548.5 | 19.41 | 19.19 |

# 4. Results and Discussion

## 4.1 Analysis of Ultrabroad Near-unity Absorption via Physical Mechanisms

### 4.1.1 Effect of Material Selection on Absorption and Impedance Matching Analysis:

In addition to the metasurface geometry, material selection plays a crucial role in achieving near-unity ultra-broadband solar absorption. Following an extensive literature survey, MXene, $Al_2O_3$, and tungsten (W) were carefully selected based on their optical properties across the UV–visible–NIR spectral region. Among the optical constants, the imaginary part of the complex refractive index, commonly known as the extinction coefficient ($k$), plays a significant role in determining the absorption of incident electromagnetic radiation. Therefore, MXene and tungsten were selected as the primary absorbing materials due to their relatively high extinction coefficients over a broad wavelength range. The absorption of electromagnetic radiation inside a material is governed by the Beer–Lambert law:

$$I(z) = I_0 e^{-\alpha z} \tag{5}$$

where $I_0$ is the incident light intensity, $I(z)$ is the transmitted intensity after propagating through a distance $z$, and $\alpha$ is the absorption coefficient. It is related to the extinction coefficient by:

$$\alpha = \frac{4\pi k}{\lambda} \tag{6}$$

where $\lambda$ is the wavelength of the incident electromagnetic wave. Equation (9) indicates that larger values of the extinction coefficient led to stronger attenuation of electromagnetic waves and consequently, higher optical absorption.

Figure 6(a) presents the wavelength-dependent refractive index and extinction coefficient of MXene. MXene serves as the top dual split-ring star-shaped metasurface layer and exhibits extinction coefficient values ranging approximately from 0.7 to 1.5 within the wavelength range of 0.3–1.0 μm. Although these values contribute to optical absorption, the exceptionally high absorption observed in this spectral region cannot be attributed solely to intrinsic material losses. Instead, the subwavelength metasurface geometry facilitates strong confinement and localization of electromagnetic energy within a small volume, thereby enhancing light–matter interaction. The contribution of these resonant electromagnetic modes is discussed in detail in Section 4.2–4.4. As the wavelength increases towards the near-infrared region, the extinction coefficient of MXene gradually increases and reaches approximately 4.8 near 3.5 μm. This substantial increase in $k$ indicates that intrinsic material absorption becomes increasingly dominant at longer wavelengths, thereby contributing significantly to the observed ultra-broadband absorption characteristics.

The optical properties of $Al_2O_3$ are shown in Fig. 6(b). The extinction coefficient of $Al_2O_3$ remains nearly zero throughout the investigated wavelength range, indicating negligible optical absorption. Consequently, $Al_2O_3$ primarily functions as a dielectric spacer and anti-reflection layer rather than an absorbing medium. Owing to its finite real value of the refractive index, it modifies the phase of the incident light and promotes constructive and destructive interference through multiple reflections between the upper MXene layer and the lower metallic layer. Figure 6(c) illustrates the optical properties of tungsten, which serves as the bottom metallic layer. Tungsten possesses a significantly large extinction coefficient throughout the considered wavelength range and therefore effectively suppresses transmission through the absorber. The penetration depth of electromagnetic waves inside a material is characterized by the skin depth, given by:

$$\delta = \frac{\lambda}{2\pi k} \tag{7}$$

where $\delta$ denotes the skin depth. Equation (10) indicates that the penetration depth decreases with increasing extinction coefficient. Since MXene exhibits moderate values of $k$, incident electromagnetic waves can penetrate into the material over a finite depth, which is clearly observed in the absorbed power density distributions shown in Fig. 9(d–f). In contrast, tungsten possesses much larger extinction coefficients, resulting in an extremely small skin depth. Consequently, electromagnetic waves cannot penetrate deeply into the tungsten layer, leading to negligible transmission through the absorber.

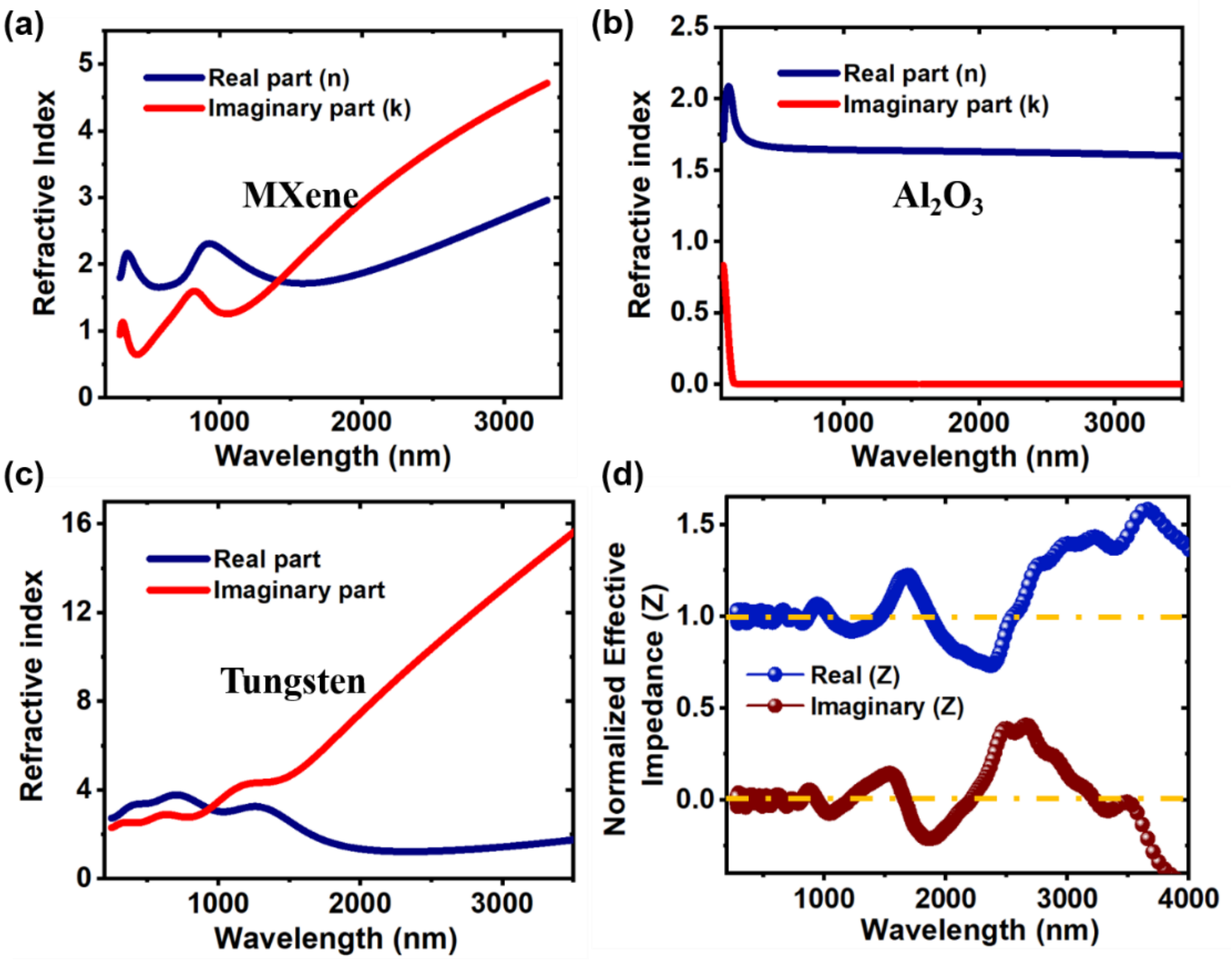

**Fig. 6.** Optical properties of the constituent materials and impedance matching analysis of the proposed absorber: (a) MXene, (b) $Al_2O_3$ spacer, (c) tungsten ground layer, and (d) real and imaginary parts of the normalized effective impedance, demonstrating excellent impedance matching over a broad spectral range.

To further investigate the absorption mechanism, the normalized effective impedance of the metastructure was analyzed, as shown in Fig. 6(d). The intrinsic impedance of free space is given by:

$$Z_0 = \sqrt{\frac{\mu_0}{\varepsilon_0}} \approx 377\ \Omega \tag{8}$$

where $\mu_0$ and $\varepsilon_0$ are the permeability and permittivity of free space, respectively. Similarly, the effective impedance of the metastructure can be expressed as:

$$Z = \sqrt{\frac{\mu}{\varepsilon}} \tag{9}$$

where $\mu$ and $\varepsilon$ represent the effective permeability and effective permittivity of the absorber structure. According to impedance matching theory, maximum absorption occurs when the effective impedance of the absorber approaches that of free space ($Z \approx Z_0$). Under this condition, reflection is minimized and ideally approaches zero. Therefore, for perfect impedance matching $A = 1$. The normalized effective impedance can be retrieved from the scattering parameters as [34]:

$$Z_{\text{eff}}(\lambda) = \frac{Z}{Z_0} = \sqrt{\frac{(1 + S_{11})^2 - S_{21}^2}{(1 - S_{11})^2 - S_{21}^2}} \tag{10}$$

where $S_{11}$ and $S_{21}$ represent the reflection and transmission coefficients of the metastructure, respectively. Since the effective impedance is a complex quantity, it can be expressed as:

$$Z_{\text{eff}} = \text{Re}\,(Z_{\text{eff}}) + i\,\text{Im}\,(Z_{\text{eff}}) \tag{11}$$

For ideal impedance matching, $Z = Z_0$, which results in $Z_{\text{eff}} = 1$, Therefore, the ideal impedance matching condition requires $\text{Re}\,(Z_{\text{eff}}) = 1$ and $\text{Im}\,(Z_{\text{eff}}) = 0$. Figure 6(d) demonstrates that the real part of the normalized effective impedance remains very close to unity, while the imaginary part remains close to zero over a broad wavelength range extending approximately up to 1000 nm. Beyond this wavelength, slight deviations from the ideal impedance matching condition are observed; however, the impedance remains sufficiently close to the free-space value throughout the investigated wavelength range up to 4000 nm. These results confirm excellent impedance matching between the incident electromagnetic wave and the proposed metastructure, thereby minimizing reflection losses and enabling near-unity ultra-broadband solar absorption.

### 4.1.2 Electric Field Distribution Analysis:

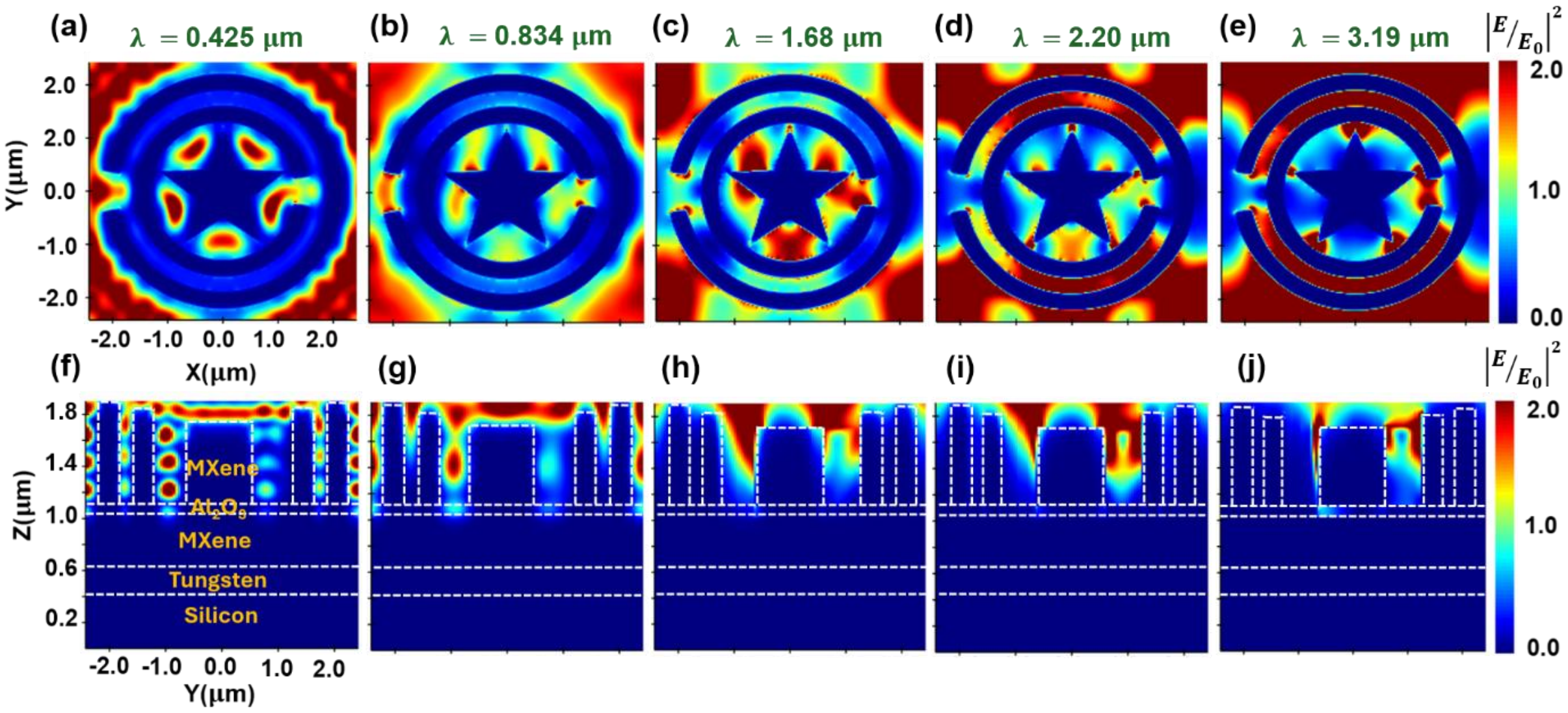

**Fig. 7.** Normalized electric field intensity ($|E/E_0|^2$) distributions at resonance wavelengths of 0.425, 0.834, 1.68, 2.20, and 3.19 μm. (a–e) XY-plane views and (f–j) corresponding YZ cross-sectional views, illustrating plasmonic resonances responsible for ultra-broadband absorption.

The electric-field distributions at the principal resonance wavelengths provide further insight into the origin of the broadband absorption, as shown in Fig. 7. At 425 nm [Figs. 7(a) and 7(f)], intense field confinement occurs in the narrow gap between the central star and inner split ring, indicating a gap plasmonic resonance (GPR) arising from strong near-field coupling between the adjacent MXene resonators. At 0.834 μm [Figs. 7(b) and 7(g)], the field becomes more localized around the sharp tips of the star and the adjacent inner split ring, suggesting a localized plasmonic resonance (LPR) coupled with the star–ring gap mode. At 1.68 μm [Figs. 7(c) and 7(h)], enhanced fields are distributed around the star tips and both split-ring regions, indicating a hybridized plasmonic mode resulting from near-field coupling among the central star, inner split ring, and outer split ring. At 2.20 μm [Figs. 7(d) and 7(i)], the electric field is predominantly concentrated within the gap between the inner and outer split rings and around their openings, characteristic of a split-ring gap-coupling mode. At the longer wavelength of 3.19 μm [Figs. 7(e) and 7(j)], the field is mainly localized around the upper MXene resonators, particularly near the split-ring edges and openings, indicating a coupled split-ring plasmonic mode. The corresponding YZ-plane distributions [Figs. 7(f)–7(j)] show that the field remains primarily confined within the upper MXene layer, with varying penetration into the $Al_2O_3$ spacer depending on the resonance wavelength. The distinct localization of the electric field across the star–ring gaps, sharp star tips, and split-ring edges demonstrates that multiple coupled resonant modes contribute to the broadband response. Their spectral overlap and hybridization provide sustained near-field enhancement and facilitate efficient electromagnetic energy dissipation within the lossy MXene layer, thereby supporting the near-unity ultra-broadband absorption of the proposed metastructure.

### 4.1.3 Magnetic Field Distribution Analysis:

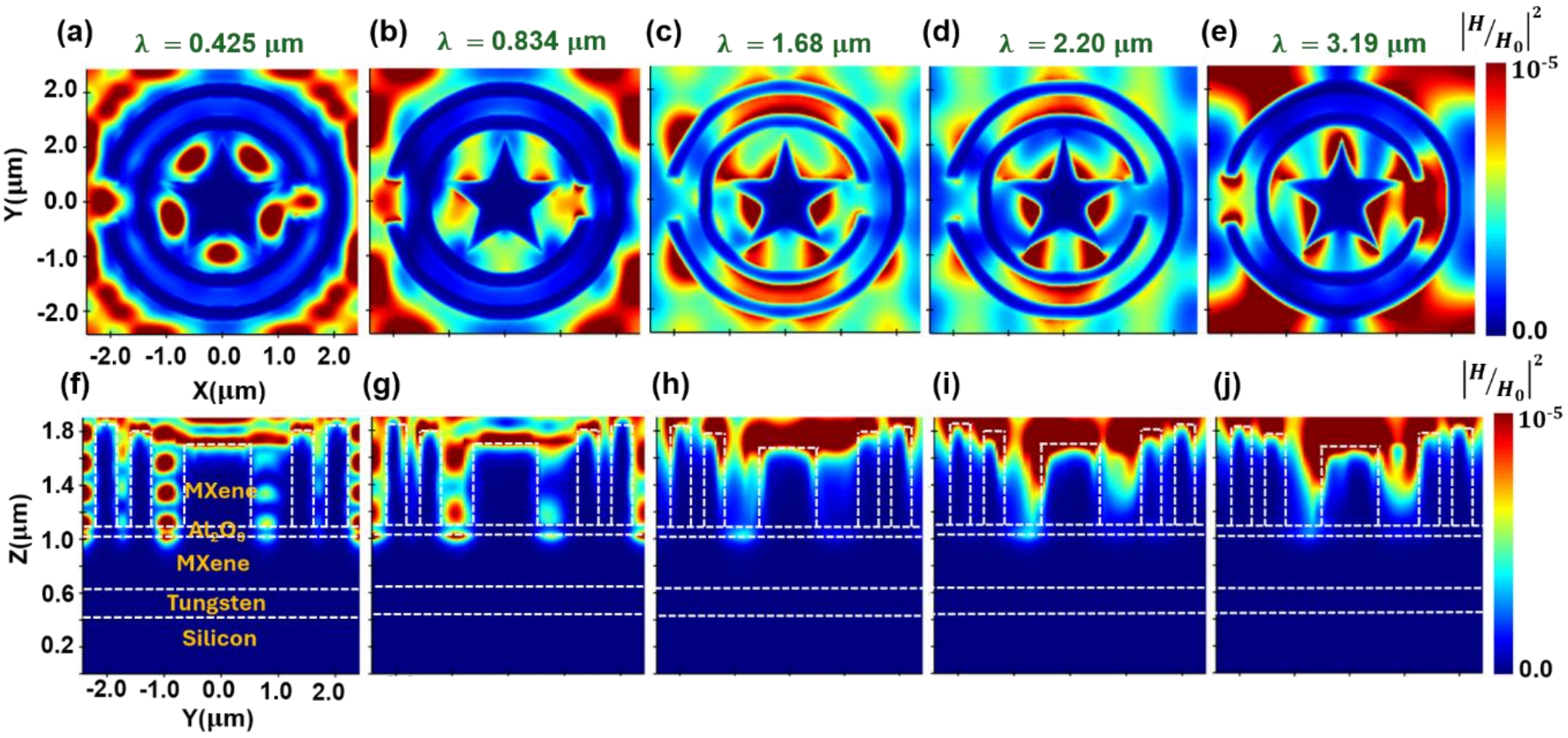

**Fig. 8.** Normalized magnetic field intensity ($|H/H_0|^2$) distributions at resonance wavelengths of 0.425, 0.834, 1.68, 2.20, and 3.19 μm. (a–e) XY-plane views and (f–j) corresponding YZ cross-sectional views, showing magnetic resonances that enhance broadband light absorption.

The magnetic-field distributions, $|H/H_0|^2$, at the principal resonance wavelengths are shown in Fig. 8. At 0.425 μm [Figs. 8(a) and 8(f)], strong magnetic-field localization is observed in the narrow region between the central star and inner split ring, with additional enhancement extending toward the outer split ring. The YZ-plane distribution [Fig. 8(f)] reveals pronounced magnetic-field confinement within the $Al_2O_3$ spacer, indicating strong electromagnetic interaction between the upper $Ti_3C_2T_x$ metasurface and the dielectric layer. At 0.834 μm [Figs. 8(b) and 8(g)], the magnetic field becomes more concentrated around the star edges and split-ring openings, while appreciable field intensity remains within the spacer. At 1.68 μm [Figs. 8(c) and 8(h)], enhanced magnetic fields are distributed around the star tips and the inner and outer split-ring regions, indicating strong coupling among the constituent resonators. At 2.20 μm [Figs. 8(d) and 8(i)], the magnetic field is primarily localized around the split-ring openings and the gap between the inner and outer rings. At 3.19 μm [Figs. 8(e) and 8(j)], pronounced magnetic-field enhancement is observed around the star tips, split-ring openings, and outer-ring edges, while the YZ-plane distribution shows that the magnetic field is predominantly confined near the upper $Ti_3C_2T_x$ layer with limited penetration into the $Al_2O_3$ spacer.

The pronounced magnetic-field confinement at these resonant positions indicates strong electromagnetic coupling within the dual split-ring star geometry. The magnetic response is particularly enhanced in the star–ring and ring–ring regions, where the closely spaced resonators support strong near-field interaction and gap-confined modes. Meanwhile, magnetic-field enhancement around the star tips and split-ring edges indicates localized resonant excitation. The coexistence of these coupled resonant modes enhances electromagnetic energy confinement within the $Ti_3C_2T_x$ layer and promotes efficient dissipation of the incident optical energy. The resulting interaction among multiple resonant modes contributes to the broad spectral absorption and supports the near-unity ultra-broadband response of the proposed metastructure.

### 4.1.4 Poynting Vector and Absorbed Power Density Analysis:

To further elucidate the energy transport and absorption mechanisms within the proposed metastructure, Poynting vector and absorbed power density analyses were performed, as shown in Fig. 9. The time-averaged Poynting vector is given by [59]:

$$\mathrm{S} = \frac{1}{2}\mathrm{Re}(\mathrm{E} \times \mathrm{H}^{*}) \tag{12}$$

where $\mathrm{E}$ and $\mathrm{H}$ are the complex electric and magnetic field vectors, respectively, and (*) denotes the complex conjugate. The complex electric field and magnetic field vectors can be expressed as:

$$\mathrm{E} = (E_x + iE'_x)\hat{x} + (E_y + iE'_y)\hat{y} + (E_z + iE'_z)\hat{z} \tag{13}$$

$$\mathrm{H} = (H_x + iH'_x)\hat{x} + (H_y + iH'_y)\hat{y} + (H_z + iH'_z)\hat{z} \tag{14}$$

where $E_x, E_y, E_z$ and $H_x, H_y, H_z$ are the real components, while $E'_x, E'_y, E'_z$ and $H'_x, H'_y, H'_z$ denote the corresponding imaginary components extracted from the field and power monitors positioned along the YZ cross-sectional plane of the metastructure. The Poynting vector magnitude was then calculated and visualized using color maps, while the arrows indicate the direction of electromagnetic energy flow.

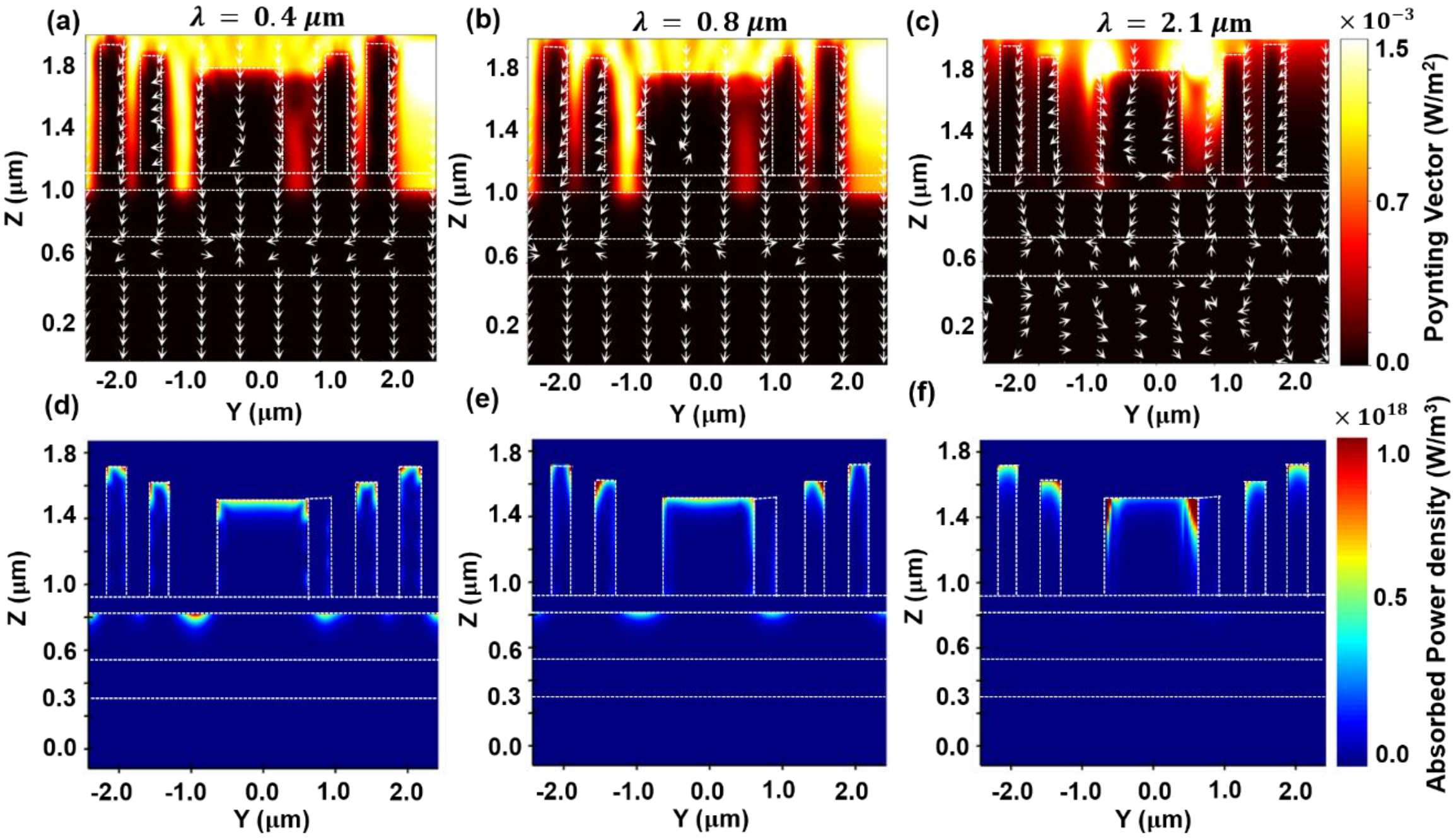

**Fig. 9.** Poynting vector distributions at (a) 0.4 μm, (b) 0.8 μm, and (c) 2.1 μm, illustrating the electromagnetic energy flow and the corresponding absorbed power density distributions at (d) 0.4 μm, (e) 0.8 μm, and (f) 2.1 μm, showing optical power dissipation within the proposed metastructure.

Figures 9(a) and 9(b) show that at wavelengths of 0.4 μm and 0.8 μm, the electromagnetic energy is strongly concentrated within the gaps of the upper MXene metasurface. The Poynting vector magnitude gradually decreases along the propagation direction towards the lower layers, indicating progressive attenuation of the incident energy. Near the lower MXene and tungsten layers, the energy flow bends towards the transverse direction due to the strong attenuation introduced by the highly lossy tungsten layer. Although a small number of vectors appear inside the silicon substrate, their magnitudes are nearly negligible, confirming the suppression of energy transmission through the structure. At 3.19 μm [Fig. 9(c)], the electromagnetic energy remains predominantly confined within the upper MXene metasurface, while only a small fraction penetrates into the $Al_2O_3$ spacer layer. Consequently, the energy flow direction bends near the MXene–$Al_2O_3$ interface, indicating substantial attenuation before reaching the lower layers. The remaining energy is further dissipated within the lower MXene layer, and the Poynting vectors exhibit an additional directional change near the MXene–tungsten interface. The distorted vectors observed within the silicon substrate possess negligible magnitude, again confirming almost complete absorption of the incident electromagnetic energy before transmission can occur.

The energy-flow behavior revealed by the Poynting vector analysis is strongly supported by the absorbed power density distributions shown in Fig. 9(d)–9(f). The absorbed power density expression should be written as [59]:

$$P_{\text{abs}} = \frac{\omega\varepsilon_0}{2} \int_V \text{Im}\,[\varepsilon(\mathbf{r}, \omega)] \mid \mathbf{E}(\mathbf{r}, \omega) \mid^2 \, dV \tag{15}$$

where $\varepsilon(\mathrm{r}, \omega)$ denotes the complex dielectric permittivity of the material. Since $\varepsilon = (n + ik)^2$, the imaginary part of the permittivity can be expressed as $\text{Im}(\varepsilon) = 2nk$, indicating that the extinction coefficient $k$ directly governs electromagnetic energy dissipation within the material.

Figure 9(d) shows that at 0.4 μm, significant optical power is absorbed within the upper MXene metasurface and at the $Al_2O_3$/lower-MXene interface, particularly around the gap regions where strong electromagnetic confinement occurs. At 0.8 μm [Fig. 9(e)], the absorbed power at the lower interface decreases, while energy dissipation becomes predominantly concentrated within the upper metasurface, especially around the inner-ring edges and resonant regions. At the longer wavelength of 3.19 μm [Fig. 9(f)], optical power absorption becomes highly localized near the sharp tips of the star-shaped resonator, where intense electric field enhancement occurs. Only negligible absorption is observed below the $Al_2O_3$ layer because the electromagnetic waves are strongly attenuated before reaching the lower regions of the structure. Notably, the absorbed power density reaches values on the order of $10^{18}$ W $m^{-3}$, demonstrating extremely efficient confinement and dissipation of electromagnetic energy within a very small volume. The combined Poynting vector and absorbed power density analyses therefore confirm that the proposed metastructure achieves near-unity ultra-broadband absorption through efficient energy trapping, strong local field enhancement, and rapid electromagnetic energy dissipation within the MXene-based resonant architecture.

## 4.2 Angular and Polarization-Dependent Absorption Performance

For practical solar-thermal applications, the absorber should maintain high absorption under different solar incidence directions and polarization conditions. Therefore, the angular and polarization-dependent absorption performance of the proposed metastructure was systematically investigated. Figure 10(a) presents the absorption spectra under transverse electric (TE) polarization for incident angles ranging from 0° to 60° with an interval of 10°. Multiple near-unity absorption peaks are observed throughout the UV–Visible–NIR spectral region, collectively producing an ultra-broadband absorption response over the wavelength range of 280–4000 nm. Except for the normal (0°) and 10° incidences, the absorber exhibits an ultra-broadband absorption bandwidth of 3720 nm (absorption > 90%) for incident angles between 20° and 60°. The inset contour map illustrates the absorption as a function of wavelength and incident angle, where the deep red color indicates absorption exceeding 90% over a wide spectral range. The contour plot further confirms that the proposed metastructure maintains excellent absorption across the entire visible region. The corresponding average absorption values for TE polarization are shown in Fig. 10(d), yielding 97.54%, 98.83%, 99.67%, 99.84%, 99.76%, 99.69%, and 99.68% at incident angles of 0°, 10°, 20°, 30°, 40°, 50°, and 60°, respectively. The angular absorption performance under transverse magnetic (TM) polarization is shown in Fig. 10(b). Similar to the TE case, the proposed absorber exhibits excellent angular stability over the investigated wavelength range. An ultra-broadband absorption bandwidth of 3720 nm is obtained for incident angles from 10° to 60°, whereas a bandwidth of 3380 nm is achieved at normal incidence. The corresponding contour map also demonstrates consistently high absorption across a wide range of wavelengths and incident angles. As illustrated in Fig. 10(d), the average absorption exceeds 99% for all TM incident angles between 10° and 60°, reaching a maximum value of 99.86% at 30° incidence. The improved absorption at oblique incidence can be attributed to the enhanced excitation of multiple resonant modes and stronger confinement of the electromagnetic field within the metastructure.

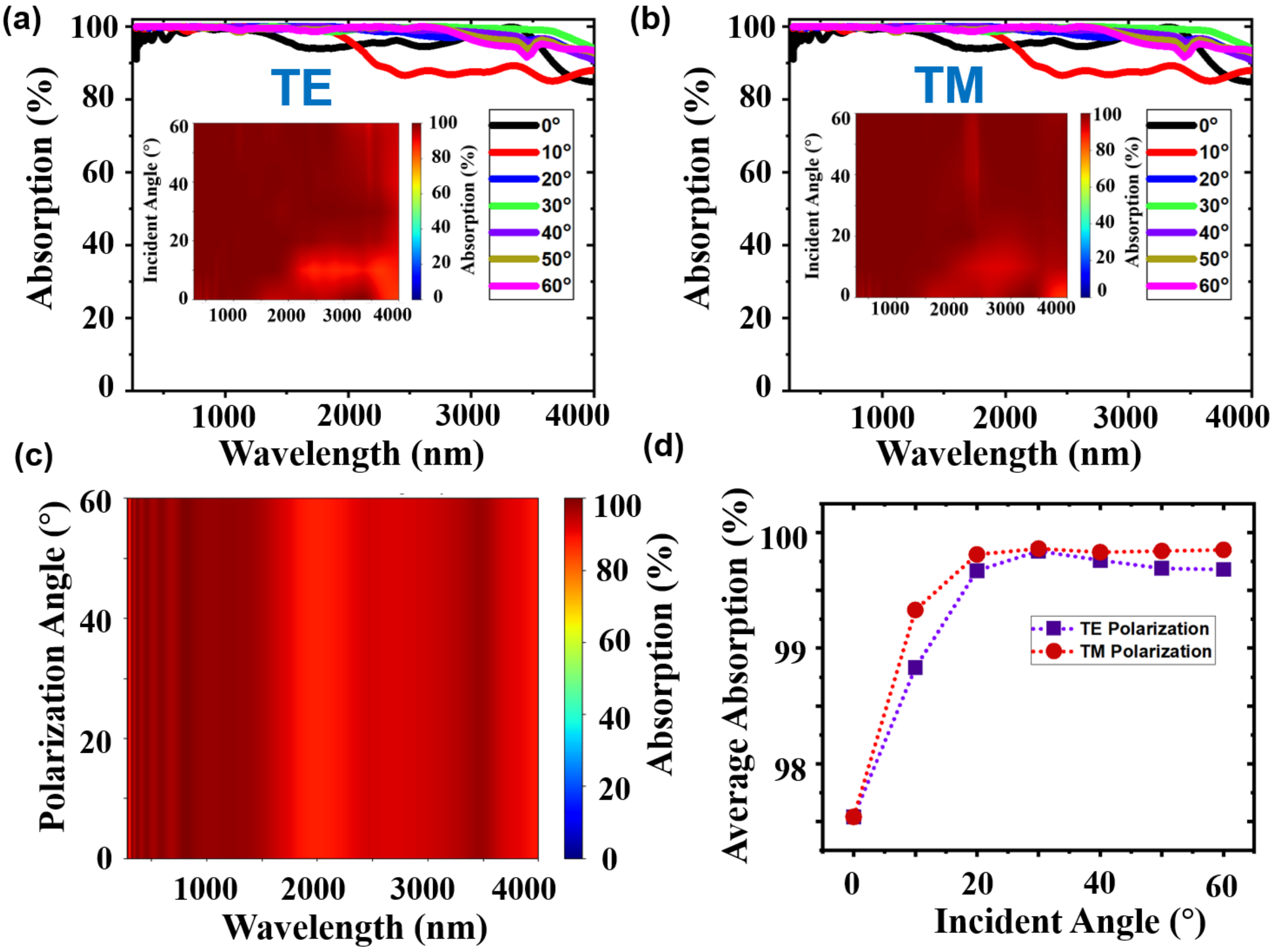

**Fig. 10.** (a) TE-polarized absorption spectra and corresponding absorption contour map for incident angles of 0°–60°. (b) TM-polarized absorption spectra and corresponding absorption contour map for incident angles of 0°–60°. (c) Absorption spectra for different polarization (azimuthal) angles ($\varphi$ = 0°–60°) at normal incidence. (d) Average absorption as a function of incident angle for TE and TM polarizations.

The polarization-angle dependence of the proposed absorber was further examined by varying the azimuthal angle ($\varphi$) from 0° to 60° while maintaining normal incidence under transverse electromagnetic (TEM) illumination, as shown in Fig. 10(c). Rotating the polarization direction changes the orientation of the electric and magnetic fields while keeping the propagation vector unchanged. It is observed that the absorption spectra remain almost identical over the entire polarization-angle range, demonstrating that the proposed metastructure is insensitive to the polarization angle. This polarization-independent behavior arises from the highly symmetric dual split-ring star geometry, which supports nearly identical resonant responses for different polarization orientations. Overall, the proposed metastructure demonstrates excellent wide-angle and polarization-insensitive absorption characteristics. These results confirm its suitability for practical solar-thermal energy harvesting, where the angle and polarization of incident sunlight continuously vary throughout the day.

Table 3 summarizes the performance of representative MXene-based solar absorbers reported in the literature, which have demonstrated broadband absorption, wide-angle operation, and polarization-insensitive responses through different resonator configurations. Building upon these developments, the proposed dual split-ring star metastructure achieves a maximum average absorptivity of 99.86%, together with a broad 3720 nm bandwidth for absorptivity above 90% and an AM1.5-weighted solar absorptance of 99.97%. Furthermore, the proposed structure maintains strong absorption for both TE and TM polarizations up to an incidence angle of 60° and exhibits negligible sensitivity to polarization rotation. The design also demonstrates robust tolerance to structural variations, with independent ±20% variations in the geometrical parameters resulting in a maximum change in average absorptivity of only 1.39%. Overall, compared with the representative MXene-based absorbers listed in Table 3, the proposed architecture offers a favourable combination of near-unity absorption, broad spectral coverage, wide-angle and polarization-stable operation, and strong structural tolerance.

**Table 3.** Comparison of the optical performance of the proposed $Ti_3C_2T_x$ MXene-based dual split-ring star metastructure with previously reported MXene-based solar absorbers.

| Ref. | Material(s) | Structure | Absorption range | Bandwidth with A > 90% | Average absorption | AM1.5 absorption efficiency | Wide-angle stability (A > 90%) | Polarization stability |
| --- | --- | --- | --- | --- | --- | --- | --- | --- |
| [26] | MXene, $SiO_2$ | Hierarchical nanohole structure | 0.3–2.5 μm | NR | 97.8% | 98.9% | Up to 60° | Yes |
| [27] | MXene | Truncated-pyramid | 0.28–4.34 μm | 4060 nm | 99.5% | NR | Up to 50° | Yes |
| [28] | MXene, Al | Rectangular-shaped thin-wire MXene resonator | 0.3–3.0 μm | NR | 95.67% | 95.2% | Up to 70° | Yes |
| [29] | MXene | Circular-rod-cavity | 0.28–3.162 μm | NR | 97.3% | 96.93% | Up to 50° | Yes |
| [30] | MXene, W | MXene–W resonator structure | 0.3–2.5 μm | 2041.4 nm | >95% | 96.7% | Up to 60° | Yes |
| [31] | MXene, TiN | Goblet-ring resonator | 0.2–3.5 μm | 2450 nm | >95% | 96.68% | NR | Yes |
| [32] | MXene, Si | MXene–dielectric–MXene | 0.3–3.3 μm | 3000 nm | 94.9% | 92% | Up to 60° | Yes |
| [33] | Au, $SiO_2$, MXene, $MgF_2$, W | Multisized metal resonators | ~ 0.3–3 μm | NR | ~80% | NR | Up to 60° | Yes |
| **This work** | **MXene, $Al_2O_3$, W** | **Dual split-ring star shaped resonator** | **0.28–4.00 μm** | **3720 nm** | **99.86%** | **99.97%** | **Up to 60°** | **Yes** |

## 4.3 Thermal Emission Performance of the Metastructure

In this section, the thermal emission characteristics of the proposed metastructure are investigated. Among the various MXene families, $Ti_3C_2T_x$ is selected because of its excellent broadband optical absorption, relatively high thermal stability, and extensive use in solar–thermal applications [ref]. Under inert conditions, $Ti_3C_2T_x$ remains thermally stable up to approximately 1000–1200 K. Beyond this temperature, the layered MXene structure gradually transforms into TiC under an inert atmosphere or $TiO_2$ under an oxidizing environment. Therefore, the proposed metastructure is expected to operate reliably within the investigated temperature range, making it suitable for low- and medium-temperature solar–thermal applications.

According to Kirchhoff's law of thermal radiation, the spectral emissivity ($\varepsilon(\lambda)$) of a material at thermal equilibrium is equal to its spectral absorptivity ($\alpha(\lambda)$). Since the proposed metastructure exhibits near-unity broadband solar absorption, it also possesses excellent thermal emission characteristics over the corresponding wavelength range. Figures 11(a)–(c) compare the thermal emission spectra of the proposed metastructure with the ideal blackbody spectrum at temperatures of 500 K, 750 K, and 1000 K, respectively. In each figure, the black shaded curve represents the ideal blackbody radiation, while the red shaded curve denotes the thermal emission spectrum of the proposed metastructure. The close agreement between the two spectra indicates that the designed metastructure behaves nearly as an ideal broadband blackbody emitter. The total thermal emittance is evaluated using [34]:

$$\varepsilon_{\text{total}} = \frac{\int_{\lambda_{\min}}^{\lambda_{\max}} \varepsilon(\lambda)\, I_B(\lambda, T)\, d\lambda}{\int_{\lambda_{\min}}^{\lambda_{\max}} I_B(\lambda, T)\, d\lambda} \qquad (16)$$

where $\varepsilon(\lambda)$ is the wavelength-dependent emissivity of the metastructure and $I_B(\lambda, T)$ is the spectral blackbody radiation intensity given by Planck's law. According to Fig. 11(d), the calculated total thermal emittance is 99.55%, 99.71%, 99.80%, and 99.86% at 500 K, 750 K, 1000 K, and 1200 K, respectively, demonstrating that the proposed metastructure closely approaches ideal blackbody emission.

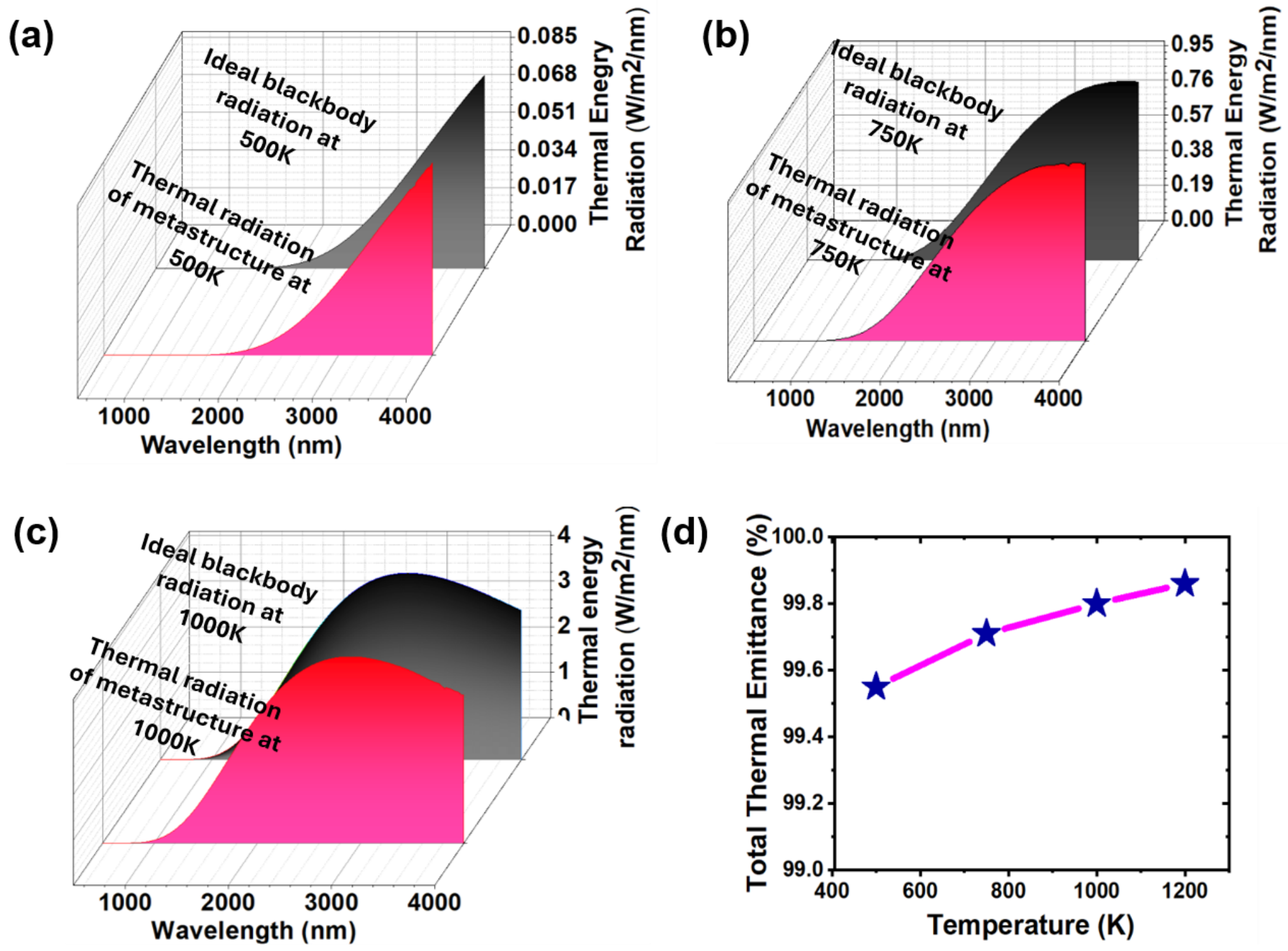

**Fig. 11.** (a–c) Spectral thermal emission of the proposed metastructure at 500, 750, and 1000 K, respectively, compared with the corresponding blackbody radiation spectra; (d) Total thermal emittance ($\varepsilon_{\text{total}}$) as a function of object temperature.

## 4.4 Theoretical Formulation and Performance Analysis of Solar Thermophotovoltaic (STPV ) Energy Conversion

Fig. 12 shows the schematic illustration of the solar thermophotovoltaic system. The total solar power incident on the MXene metasurface absorber is distributed among the absorbed, reflected, and thermally lost components. The energy balance can therefore be expressed as [60]:

$$P_{\text{solar}} = P_{\text{abs}} + P_{\text{ref}} + P_{\text{loss}} \qquad (17)$$

where $P_{\text{solar}}$ is the total concentrated solar power incident on the absorber, $P_{\text{abs}}$ is the solar power absorbed by the MXene metastructure, $P_{\text{ref}}$ is the reflected solar power, and $P_{\text{loss}}$ represents the thermal power radiated from the heated absorber to the surrounding environment.

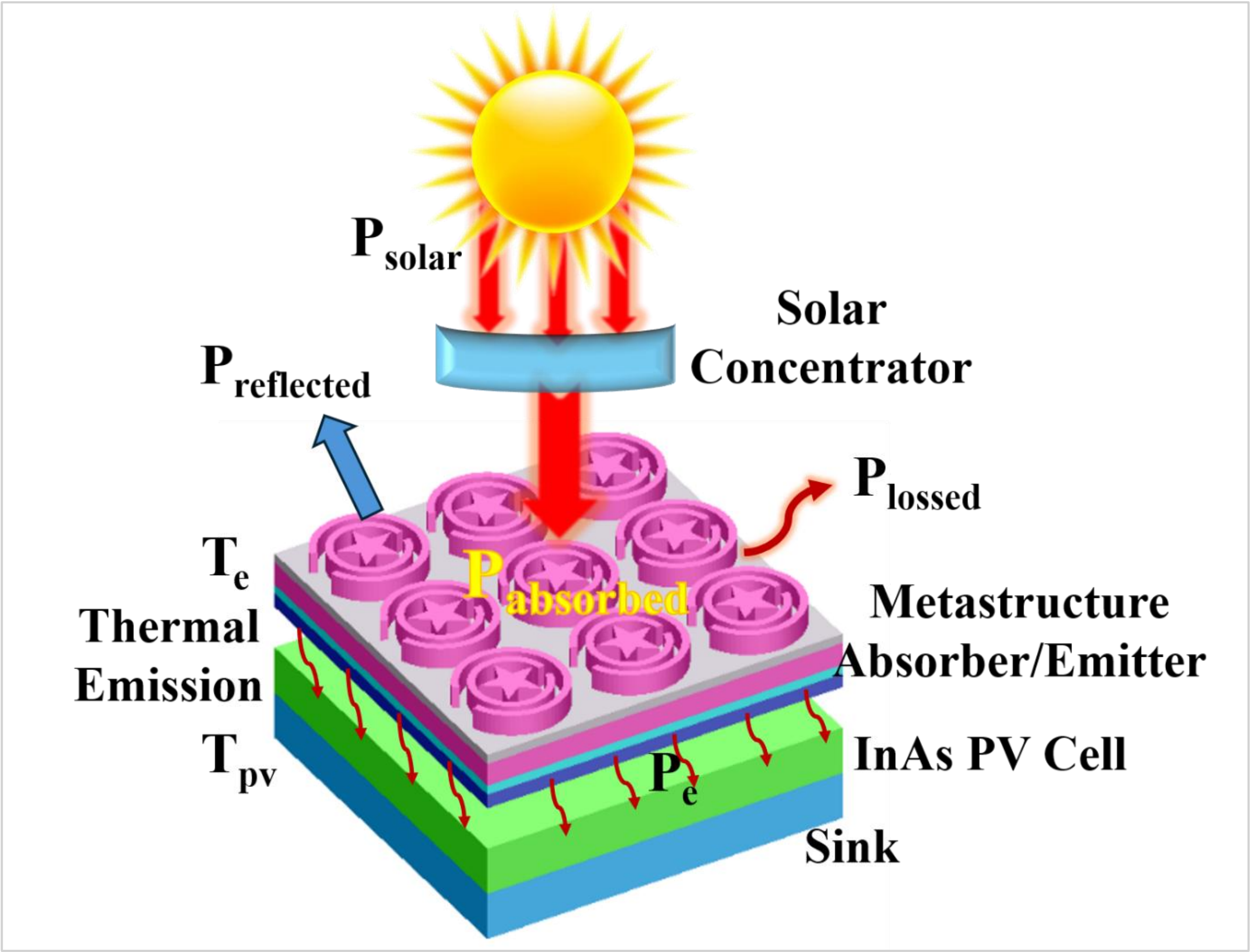

**Fig. 12.** Schematic illustration of the MXene metastructure based solar thermophotovoltaic energy conversion

The total incident solar power under concentrated illumination is given by

$$P_{\text{solar}} = C \int_0^{\infty} I_{\text{AM1.5}}(\lambda) d\lambda \tag{18}$$

where $C$ is the solar concentration factor and $I_{\text{AM1.5}}(\lambda)$ is the spectral irradiance of the AM1.5 solar spectrum.

The solar power absorbed by the MXene metastructure is determined from its spectral absorptivity and can be written as

$$P_{\text{abs}} = C \int_0^{\infty} \alpha(\lambda) I_{\text{AM1.5}}(\lambda) d\lambda. \tag{19}$$

The reflected solar power is expressed as

$$P_{\text{ref}} = C \int_0^{\infty} [1 - \alpha(\lambda)] I_{\text{AM1.5}}(\lambda) d\lambda. \tag{20}$$

As the metastructure reaches its operating temperature, a portion of the absorbed thermal energy is lost through radiation to the surroundings. The corresponding radiative loss is given by

$$P_{\text{loss}} = \epsilon_{\text{total}} \sigma (T_{\text{ob}}^4 - T_{\text{amb}}^4) \tag{21}$$

where $\epsilon_{\text{total}}$ is the effective total emissivity of the metastructure, $\sigma$ is the Stefan–Boltzmann constant, $T_{\text{ob}}$ is the object temperature, and $T_{\text{amb}}$ is the ambient temperature. It shows that the radiative heat loss increases with both emissivity and the fourth power of temperature. Consequently, at relatively low temperatures the radiative heat loss remains small, whereas it becomes increasingly significant at elevated temperatures.

## Photothermal conversion efficiency

To quantify the fraction of incident solar radiation converted into useful thermal energy, the photothermal conversion efficiency of the MXene metastructure is defined as the ratio of the useful thermal power to the incident concentrated solar power and is calculated as [34]:

$$\eta_{\text{th}} = \frac{\alpha_{\text{total}} CG - \epsilon_{\text{total}} \sigma (T_{\text{ob}}^4 - T_{\text{amb}}^4)}{CG} \tag{22}$$

where $\alpha_{\text{total}}$ is the solar absorptance, $\varepsilon_{\text{total}}$ is the total thermal emittance of the metastructure, $G = 1000 \text{ W m}^{-2}$ is the standard AM1.5 solar irradiance, $C$ is the solar concentration factor.

## Thermal emission from the metastructure

The absorbed thermal energy is subsequently converted into thermal radiation by the MXene metastructure. At thermal equilibrium, the absorber is assumed to have the same temperature as the emitter, i.e.:

$$T_{\text{a}} = T_{\text{e}} = T_{\text{ob}}. \tag{23}$$

The total thermal power emitted by the MXene structure is

$$P_{\text{e}} = \int_0^\infty \varepsilon(\lambda) I_{\text{BB}}(\lambda, T_{\text{e}}) d\lambda. \tag{24}$$

The blackbody spectral emission is calculated using Planck's law:

$$I_{\text{BB}}(\lambda, T) = \frac{2\pi hc^2}{\lambda^5} \left[ \exp\left( \frac{hc}{\lambda k_{\text{B}} T} \right) - 1 \right]^{-1}. \tag{25}$$

## Thermophotovoltaic conversion using the InAs cell

The thermal radiation emitted by the MXene metastructure is incident on the InAs PV cell and is converted into electrical power. The electrical power generated by the cell is given by

$$P_{\text{el}} = J_{\text{sc}} V_{\text{oc}} FF. \tag{26}$$

The short-circuit current density is calculated from the spectral thermal emission and the external quantum efficiency of the InAs cell:

$$J_{\text{sc}} = \frac{e}{hc} \int_0^\infty \lambda \text{ EQE}(\lambda) P_{\text{e}}(\lambda) d\lambda. \tag{27}$$

Only photons with energies greater than the InAs bandgap (0.345 eV) contribute to useful photocurrent generation. Thus, the overlap between the emitted thermal spectrum and the EQE response of the InAs cell determines the generated photocurrent.

The open-circuit voltage ($V_{oc}$) determines the maximum voltage generated by the InAs cell under thermal photon illumination and contributes to the electrical power that can be extracted from the cell. It is calculated as:

$$V_{\text{oc}} = \frac{k_{\text{B}} T_{\text{PV}}}{e} \ln\left( \frac{J_{\text{sc}}}{J_0} + 1 \right) \tag{28}$$

where $T_{\text{PV}}$ = 300K, is the temperature of the InAs PV cell, and $J_0$ is the saturation current density. The saturation current density is given by

$$J_0 = 2.555 \times 10^{-4}.T_{\mathrm{PV}}^{3}.\exp\left(-\frac{E_{\mathrm{g}}}{k_{\mathrm{B}}T_{\mathrm{PV}}}\right) \tag{29}$$

where $E_{\mathrm{g}}$ is the bandgap energy of InAs.

The fill factor is expressed as

$$FF = \left(1 - \frac{1}{y}\right)\left(1 - \frac{\ln y}{y}\right) \tag{30}$$

with

$$y = \ln\left(\frac{J_{\mathrm{sc}}}{J_0}\right). \tag{31}$$

The thermophotovoltaic conversion efficiency percentage is then defined as

$$\eta_{\mathrm{TPV}} = \frac{P_{\mathrm{el}}}{P_{\mathrm{e}}} \times 100\% \tag{32}$$

Finally, the overall STPV efficiency is obtained by combining the photothermal conversion efficiency of the MXene metastructure with the TPV conversion efficiency of the InAs cell:

$$\eta_{\mathrm{STPV}} = \eta_{\mathrm{th}}\eta_{\mathrm{TPV}} \tag{33}$$

Fig. 13(a) presents the calculated photothermal conversion efficiencies of the metastructure with varying temperature. Concentration factors C = 300, 500, 700, and 1000 correspond to 300 Suns, 500 Suns, 700 Suns, and 1000 Suns, respectively. These are equivalent to incident solar powers $3 \times 10^5$, $5 \times 10^5$, $7 \times 10^5$, and $1 \times 10^6\ \mathrm{W\,m^{-2}}$ respectively, at G = 1000 $\mathrm{W\,m^{-2}}$ . At object (metastructure) temperatures between 400 K and 500 K, it exhibits efficiencies close to 99% for all concentration factors because the radiative heat loss is still relatively small compared with the absorbed solar energy. Even at 700 K, the photothermal conversion efficiency remains above 95%, indicating excellent solar-to-thermal energy conversion. For C = 500, 700, and 1000, the efficiency remains higher than 90% up to approximately 1000 K, whereas a slight reduction is observed for C = 300 due to the comparatively lower incident solar power. At 1200 K, the efficiency decreases to approximately 60% for 300 Suns and 89% for 1000 Suns. This reduction is primarily attributed to the rapid increase in radiative heat loss with temperature, as described by the Stefan–Boltzmann law. Although the proposed metastructure maintains nearly constant solar absorption efficiency and excellent thermal emissivity over the investigated temperature range, the $T^4$-dependent increase in thermal radiation at elevated temperatures reduces the net thermal energy retained by the absorber, leading to a gradual decrease in the photothermal conversion efficiency.

As the metastructure reaches its operating temperature, the absorbed solar energy is converted into thermal radiation and emitted toward the InAs photovoltaic cell. The InAs cell has a low bandgap energy of approximately 0.35 eV, corresponding to a cutoff wavelength of $\lambda = 3.54\mu m$. Photons with wavelengths greater than this cutoff wavelength have photon energies lower than the InAs bandgap and therefore cannot generate electron–hole pairs for photovoltaic conversion [61]. Consequently, the long-wavelength portion of the thermal emission spectrum beyond 3.54 μm, highlighted by the red-shaded region in Fig. 13(b), does not contribute to the photocurrent generation of the InAs cell. This spectrally unutilized radiation can, in principle, be directed toward a thermal sink positioned near the PV cell to reduce unnecessary radiative heating of the cell. In contrast, the thermal radiation within the spectral response range of the InAs cell can contribute to photocurrent generation. As indicated by the external quantum efficiency (EQE) spectrum, the InAs cell exhibits a useful response approximately from 1.0 to 3.54 μm. Therefore, the spectral overlap between the MXene thermal emission and the EQE response of the InAs cell determines the fraction of emitted radiation that can be effectively converted into electrical power.

Figure 13(c) presents the current-density–voltage (J–V) characteristics of the InAs TPV cell for emitter temperatures ranging from 400 to 1200 K. The current density under thermal illumination can be described by the illuminated diode equation:

$$J(V) = J_{sc} - J_0 \left[ \exp\left( \frac{eV}{k_B T_{PV}} \right) - 1 \right] \tag{34}$$

where J(V) is the operating current density at voltage V, Jsc is the short-circuit current density, $J_0$ is the reverse saturation current density, $T_{PV}$ is the temperature of the InAs PV cell, e is the elementary charge, and $k_B$ is the Boltzmann constant. This relation clearly distinguishes the operating current density J(V) from Jsc, which is defined specifically at zero operating voltage. At V = 0, the diode contribution becomes zero and therefore

$$J(0) = J_{sc}.$$

Thus, the current density at zero operating voltage directly gives the short-circuit current density. As the operating voltage increases, J(V) gradually decreases because the forward-bias voltage increases the opposing diode current. When the operating voltage reaches the open-circuit voltage, the net current density becomes zero:

$$J(V_{oc}) = 0.$$

A pronounced enhancement in Jsc is observed with increasing emitter temperature. The Jsc increases from 0.001610 A $cm^{-2}$ at 400 K to 0.081902, 0.662628, 2.525258, and 6.542904 A $cm^{-2}$ at 600, 800, 1000, and 1200 K, respectively. This strong enhancement originates from the increase in thermal photon emission from the MXene metastructure with increasing emitter temperature. At higher temperatures, a substantially larger photon flux becomes available within the spectral range that contributes to photovoltaic conversion in the InAs cell. The increased photon flux generates a larger number of electron–hole pairs and consequently increases the photogenerated current [62]. The corresponding increase in Voc can be understood from the same diode relation. Under open-circuit conditions, J(Voc) = 0, giving

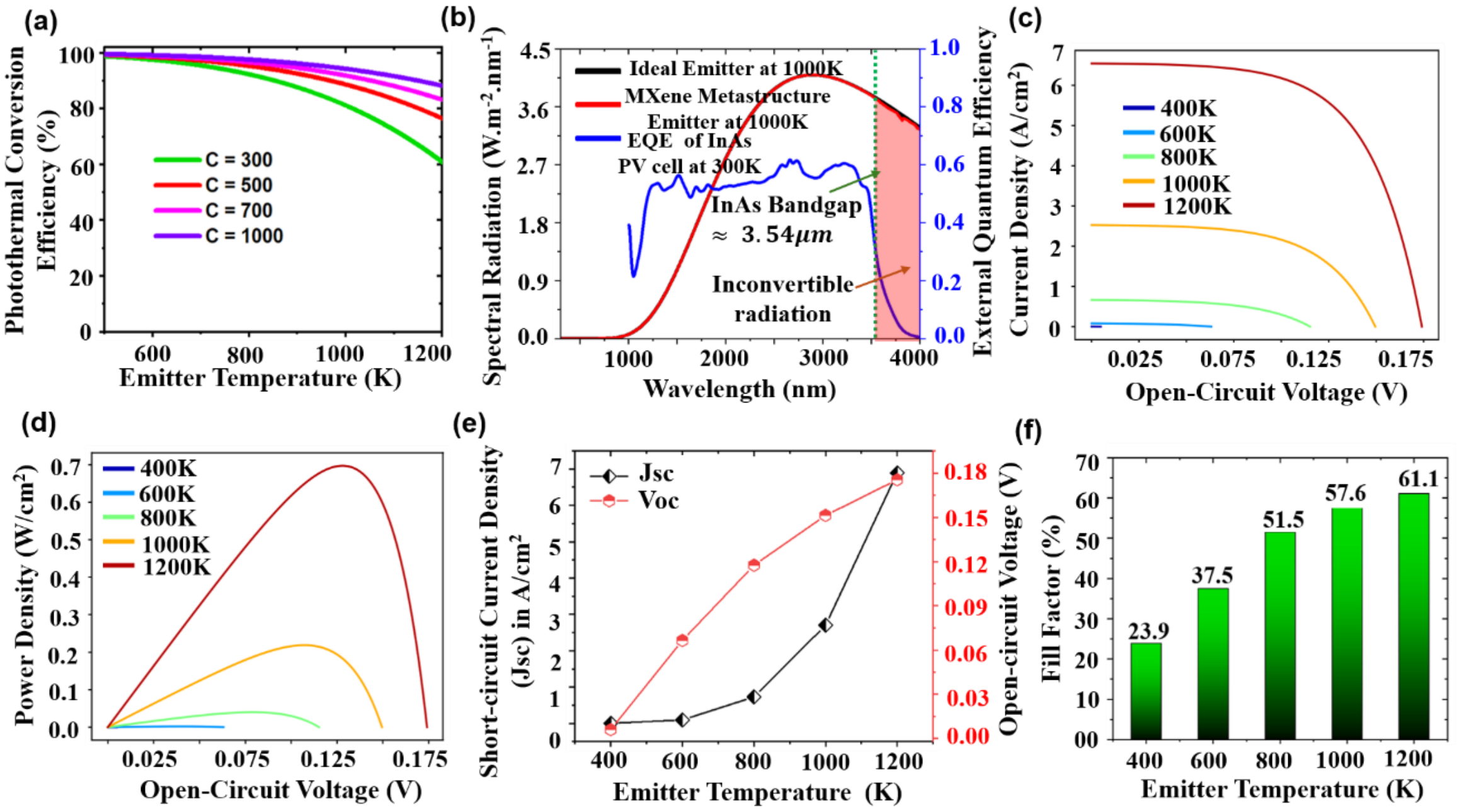

**Fig. 13** (a) Photothermal conversion efficiency of the MXene metastructure, (b) spectral radiation from the MXene metastructure together with the InAs bandgap and external quantum efficiency (EQE) of the PV cell, (c) current density–voltage (J–V) characteristics, (d) electrical power density–voltage (P–V) characteristics, (e) variation of short-circuit current density (Jsc) and open-circuit voltage (Voc) with emitter temperature, and (f) variation of fill factor (FF) with emitter temperature of the InAs TPV cell.

$$0 = J_{sc} - J_0 \left[ \exp\left( \frac{eV_{oc}}{k_B T_{PV}} \right) - 1 \right]$$

Consequently, it provides Voc given in eq (28). The substantial increase in Jsc with emitter temperature therefore leads to an increase in Voc, provided that the corresponding variation in $J_0$ does not compensate for this enhancement. In the present case, Voc increases from 0.00485 V at 400 K to 0.1741 V at 1200 K, demonstrating that the higher thermal photon flux not only increases the available photocurrent but also enhances the voltage output of the InAs TPV cell.

Figure 13(d) presents the corresponding electrical power density ($P_{el}$) as a function of operating voltage. The electrical power density is determined from the operating current density obtained from the J–V characteristics:

$$P_{el}(V) = J(V)V.$$

At low operating voltage, the increase in voltage dominates over the gradual reduction in J(V), resulting in an increase in electrical power density. Each curve reaches a maximum at the maximum-power point, where the product J(V)V becomes maximum. With further increase in voltage, J(V) decreases more rapidly, causing the electrical power density to decline. Finally, as V approaches Voc, $J(V) \rightarrow 0$, and hence $P_{el}(V) \rightarrow 0$. The maximum electrical power density exhibits a pronounced enhancement of approximately $1.87 \times 10^{-6}$ W $cm^{-2}$ at 400 K to 0.696 W $cm^{-2}$ at 1200 K. At intermediate temperatures of 600K, 800K, and 1000K, the maximum power density increases to 0.00194 W $cm^{-2}$, 0.03932 W $cm^{-2}$, and 0.217702 W $cm^{-2}$, respectively. This substantial enhancement demonstrates the strong influence of emitter temperature on the electrical power output of the InAs TPV cell. This strong enhancement results from the simultaneous increase in the available current and voltage of the InAs TPV cell. Specifically, the increase in Jsc provides a larger current output, while the increase in Voc extends the voltage range over which electrical power can be extracted.

The temperature-dependent short-circuit current density and open-circuit voltage are presented in Fig. 13(e). The Jsc values plotted in Fig. 13(e) are obtained directly from the corresponding J–V curves at V = 0, i.e., $J_{sc}(T_e) = J(V, = 0T_e)$. Both Jsc and Voc increase systematically with emitter temperature. The Jsc increases from 0.001610 A $cm^{-2}$ at 400 K to 6.542904 A $cm^{-2}$ at 1200 K, while Voc increases from 0.00485 V to 0.1741 V over the same temperature range. According to Wien’s displacement law, as the temperature increases, the peak of the radiation shifts towards the lower wavelengths that makes more radiation convertible below cutoff wavelength and therefore increases short-circuit current density. The simultaneous enhancement of these two electrical parameters confirms that increasing the emitter temperature strengthens both the current-generating and voltage-generating capabilities of the InAs TPV cell. Figure 13(f) shows the variation of the fill factor (FF) of the InAs TPV cell with emitter temperature. The FF increases progressively from 23.9% at 400 K to 37.5%, 51.5%, 57.7%, and 61.1% at 600, 800, 1000, and 1200 K, respectively. The fill factor is also defined as

$$FF = \frac{P_{max}}{J_{sc}V_{oc}} \qquad (35)$$

The increase in FF indicates that a progressively larger fraction of the available Jsc.Voc product is extracted as useful electrical power at the maximum-power point. The simultaneous enhancement of Jsc, Voc, and FF with increasing emitter temperature therefore contributes to the substantial increase in the effective conversion efficiency of the InAs TPV cell.

The efficiency of the proposed MXene metastructure–InAs PV cell system is further evaluated to quantify the conversion of incident thermal radiation into useful electrical power. Figure 14(a) presents the variation of the maximum electrical power density and TPV efficiency with emitter temperature. The maximum electrical power density, $P_{el}$, increases substantially from approximately $2.0 \times 10^{-6}$ W $cm^{-2}$ at 400 K to $1.940 \times 10^{-3}$, $3.9321 \times 10^{-2}$, 0.217702, and 0.695896 W $cm^{-2}$ at 600, 800, 1000, and 1200 K, respectively. Over the same temperature range, the incident thermal power density from the emitter ($P_e$) increases from 0.0011283 W $cm^{-2}$ at 400 K to $6.07187 \times 10^{-2}$, 0.525709, 2.154923, and 6.020590 W $cm^{-2}$ at 600, 800, 1000, and 1200 K, respectively. According to eq (32), the TPV efficiency increases from 0.1659% at 400 K to 3.1954%, 7.4795%, 10.1026%, and 11.5586% at 600, 800, 1000, and 1200 K, respectively, with intermediate values of 0.9920%, 5.5463%, 8.9730%, and

10.9441% at 500, 700, 900, and 1100 K, respectively. The simultaneous increase in electrical output and incident thermal power determines the observed temperature dependence of $\eta_{\mathrm{TPV}}$ . At lower temperatures, the maximum electrical power increases more rapidly relative to the incident thermal power, resulting in a pronounced increase in conversion efficiency. At higher temperatures, although the electrical output continues to increase, the incident thermal power also rises substantially, leading to a progressively smaller increase in the ratio $P_{el}/P_e$. Consequently, the TPV efficiency gradually approaches a slower rate of improvement at elevated emitter temperatures [63].

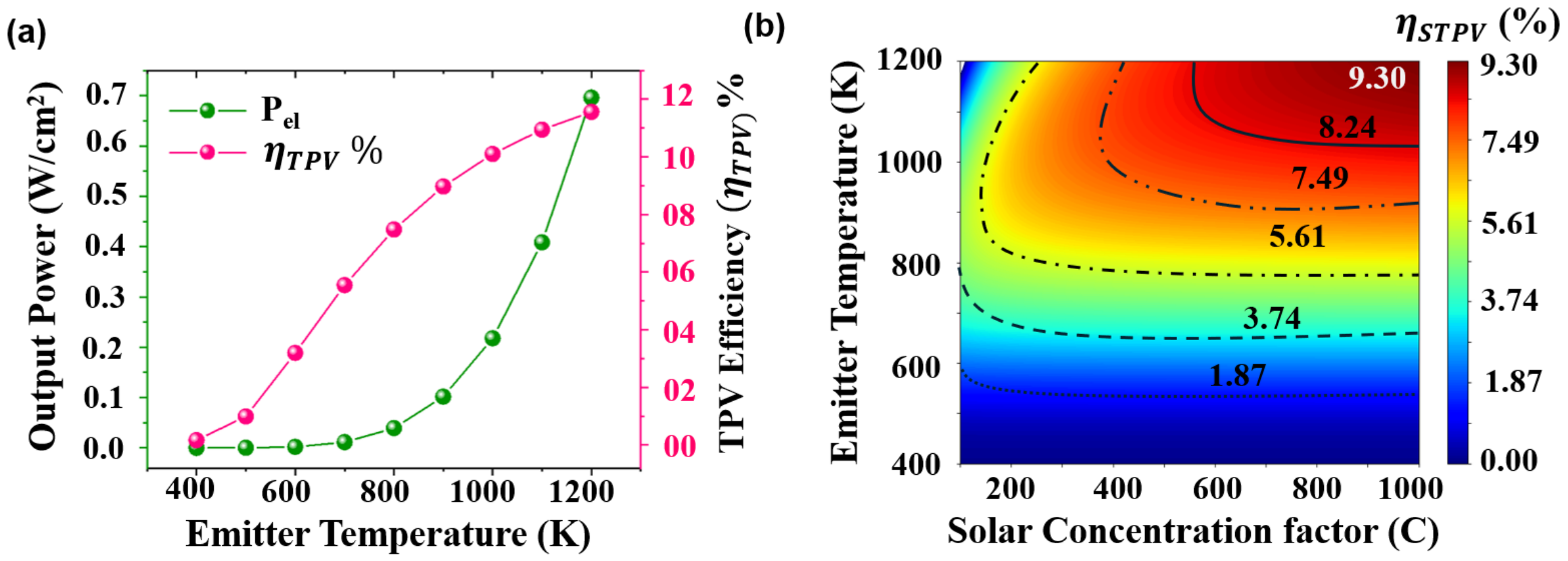

**Fig. 14**. (a) Variation of maximum electrical power density and TPV conversion efficiency with emitter temperature, and (b) SPTV conversion efficiency as a function of emitter temperature and solar concentration factor at an incident AM1.5 solar irradiance of 1000 W $m^{-2}$.

The dependence of SPTV efficiency on emitter temperature and solar concentration factor is presented in Fig. 14(b). The AM1.5 solar irradiance (G) is maintained at 1000 W $m^{-2}$, while the concentration factor is varied from 100 to 1000. Using eq (33), $\eta_{\mathrm{STPV}}$ was calculated, with a maximum efficiency of 9.30% obtained at 1200 K and C = 1000. The contour plot shows that $\eta_{\mathrm{STPV}}$ is mainly governed by the emitter temperature. At temperatures below approximately 700 K, increasing the concentration factor produces only a relatively small change in $\eta_{\mathrm{STPV}}$. In this regime, the electrical power generated through the TPV pathway remains comparatively low, so the increase in solar input associated with concentration does not translate into a proportionally large increase in the overall electrical output. Above approximately 800 K, the effect of concentration becomes increasingly noticeable. The efficiency increases toward the upper-right region of the contour map, where both emitter temperature and concentration factor are high. This behavior indicates that increasing C becomes progressively more beneficial when the emitter temperature is sufficiently high to support a stronger TPV contribution. The contour lines at 1.87%, 3.74%, 5.61%, 7.49%, and 8.24% illustrate the progressive expansion of the higher-efficiency region with increasing emitter temperature and concentration factor. The maximum $\eta_{\mathrm{STPV}}$ of 9.30% is achieved at 1200 K and C = 1000. Thus, the SPTV efficiency enhancement results from the combined effect of increasing the thermally generated electrical output with emitter temperature and increasing the solar energy supplied to the system through concentration. The weak dependence on C at lower temperatures and the stronger diagonal enhancement at higher temperatures demonstrate the coupled influence of emitter temperature and solar concentration on the overall SPTV conversion efficiency.

## 4.5 Fabrication Feasibility and Structural Tolerance Analysis

### 4.5.1 Fabrication feasibility of the proposed structure

A possible fabrication route for the proposed $Ti_3C_2T_x$ MXene-based dual split-ring star metastructure is illustrated in Fig. 15. The fabrication begins with a cleaned Si substrate, followed by deposition of a 195 nm tungsten (W) back-reflector layer using DC magnetron sputtering. A $Ti_3C_2T_x$ MXene film with a thickness of approximately 480 nm is then deposited on the W layer using a controlled spray-coating process, which provides a scalable approach for forming $Ti_3C_2T_x$ thin films over relatively large areas [64]. Subsequently, an $Al_2O_3$ spacer layer with a thickness of 110 nm is deposited over the lower MXene layer. Atomic layer deposition (ALD) can be employed to achieve accurate control over the $Al_2O_3$ thickness. A second $Ti_3C_2T_x$ layer is then deposited on the $Al_2O_3$ spacer to form the upper absorbing layer. The dual split-ring star geometry is subsequently defined on the upper MXene layer using electron-beam lithography (EBL). For this process, an electron-beam resist is first coated onto the top $Ti_3C_2T_x$ layer, followed by EBL exposure and development to form the desired resist pattern. The exposed $Ti_3C_2T_x$ regions are then selectively removed using a wet-etching process, followed by resist removal and lift-off to obtain the patterned dual split-ring star MXene metasurface. Wet-etch-based patterning of $Ti_3C_2T_x$ films has been experimentally demonstrated, supporting the feasibility of this approach [65]. The resulting multilayer structure consists of patterned $Ti_3C_2T_x/Al_2O_3/Ti_3C_2T_x/W/Si$, consistent with the geometry used in the numerical simulations. This proposed fabrication route provides independent control over the layer thicknesses and lateral dimensions of the metasurface elements and therefore offers a feasible pathway for experimental realization of the designed absorber.

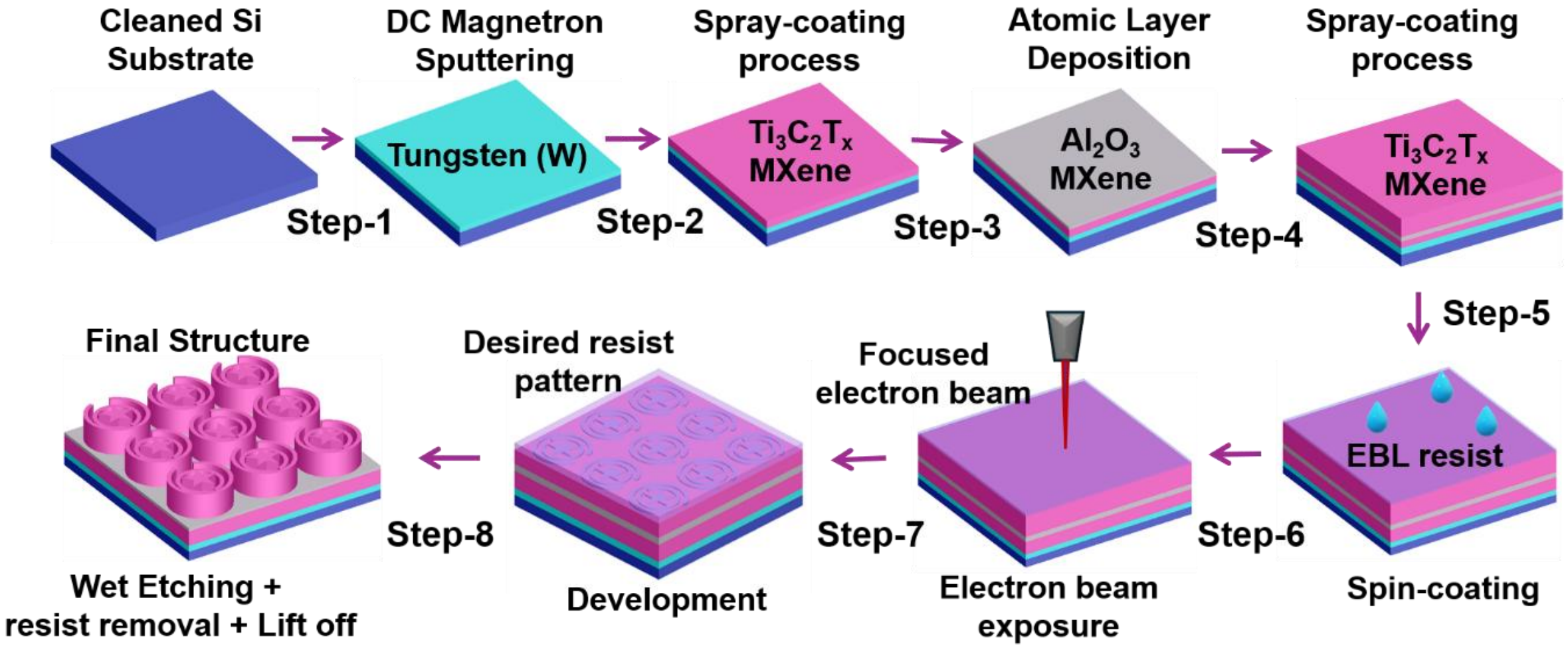

**Fig. 15.** Schematic illustration of the proposed fabrication process for the $Ti_3C_2T_x$ MXene-based dual split-ring star metastructure.

### 4.5.2 Tolerance study of the proposed structure

To assess the robustness of the optimized design against fabrication-induced dimensional deviations, a tolerance analysis was performed by independently varying each of the eight structural parameters by ±20% while keeping all other parameters at their optimized values. The corresponding average absorptivity over 280–4000 nm is summarized in Table 4. The optimized structure exhibits an average absorptivity of 97.54% under normal incidence illumination. The maximum reduction in average absorptivity is 1.39% for a −20% variation in the outer split-ring height ($h_4$), followed by 1.19% for a +20% variation in the star height ($h_6$). The remaining parameters produce changes of less than 1% in average absorptivity. Notably, variations in the $Al_2O_3$ spacer thickness ($h_1$) result in only negligible changes, with the average absorptivity remaining between 97.48% and 97.54%. Overall, the relatively small variation in absorption performance over a ±20% dimensional range demonstrates the robustness of the optimized metastructure and indicates a reasonable tolerance to fabrication-related deviations.

**Table 4.** Fabrication tolerance study of the proposed metastructure under ±20% variations in the geometrical parameters.

| Parameters | Optimized Value | Variation | Average Absorptivity after variation (%) (Normal Incidence) | Optimized Average Absorptivity (%) | Change in Absorptivity (%) |
| --- | --- | --- | --- | --- | --- |
| $h_1$ | 110 nm | +20% (132 nm) | 97.48 | 97.54 | 0.06 |
| | | −20% (88 nm) | 97.54 | | 0.00 |
| $h_2$ | 480 nm | +20% (576 nm) | 97.18 | | 0.36 |
| | | −20% (384 nm) | 97.11 | | 0.43 |
| $h_3$ | 195 nm | +20% (234 nm) | 96.59 | | 0.95 |
| | | −20% (156 nm) | 96.84 | | 0.70 |
| $h_4$ | 808 nm | +20% (969.6 nm) | 97.11 | | 0.43 |
| | | −20% (646.4 nm) | 96.15 | | 1.39 |
| $h_5$ | 705 nm | +20% (846 nm) | 96.81 | | 0.73 |
| | | −20% (564 nm) | 97.01 | | 0.53 |
| $h_6$ | 550 nm | +20% (660 nm) | 96.35 | | 1.19 |
| | | −20% (440 nm) | 97.38 | | 0.16 |
| $\alpha_1$ | 20° | +20% (24°) | 96.95 | | 0.59 |
| | | −20% (16°) | 96.81 | | 0.73 |
| $\alpha_2$ | 20° | +20% (24°) | 96.82 | | 0.72 |
| | | −20% (16°) | 96.88 | | 0.66 |

## 8. Conclusion:

In summary, We have proposed and optimized a $Ti_3C_2T_x$ MXene-based metastructure for efficient solar absorber and solar thermophotovoltaic energy conversion. The synergistic coupling between the central star and dual split-ring resonators is validated by electric- and magnetic-field distributions, impedance matching, Poynting-vector evolution, and power-absorption profiles provide complementary physical insights into the origin of the near-unity broadband absorption. By combining different resonance mode, our metastructure achieves a maximum average absorptivity of 99.86% over a 3720 nm bandwidth above 90% absorptivity, together with an AM1.5-weighted solar absorptance of 99.97%. Stable absorption is maintained for both TE and TM polarizations up to 60° incidence, while independent ±20% variations in the geometrical parameters result in a maximum average absorptivity variation of only 1.39%, demonstrating strong tolerance to structural and fabrication-induced variations. To establish its practical energy-conversion capability, the optimized metastructure is further integrated with an InAs PV cell, forming a solar absorption–thermal emission–photovoltaic conversion pathway. The resulting thermal-to-electric analysis yields a maximum electrical power density of 0.696 W $cm^{-2}$ and a short-circuit current density of 6.54 A $cm^{-2}$ at 1200 K, with a maximum TPV efficiency of 11.56%. Under concentrated solar irradiation, the integrated system achieves a maximum STPV efficiency of 9.30% at 1200 K and a solar concentration factor of 1000. These results demonstrate that the strong broadband absorption and thermal emission characteristics of the MXene metastructure can be effectively translated into useful electrical power through InAs photovoltaic conversion. Machine-learning-assisted regression combined with genetic-algorithm optimization provides an efficient approach for exploring the multidimensional design space while reducing the computational burden of exhaustive electromagnetic simulations. In addition, the proposed architecture offers a feasible fabrication pathway through solution-based MXene deposition combined with established lithographic and etching techniques. Overall, the proposed MXene metastructure–InAs PV architecture provides a promising platform for medium-temperature solar thermophotovoltaic energy conversion, while experimental fabrication and thermal testing will be important for validating its performance under practical operating conditions.